\documentclass[a4paper,UKenglish,cleveref,numberwithinsect]{lipics-v2021}
\usepackage{mathtools}
\usepackage{booktabs,tabularx,array}
\usepackage{tikz}
\usetikzlibrary{positioning,arrows.meta,calc}
\newcommand{\F}{\mathbb F}

\newcommand{\sn}{s_N}
\nolinenumbers

\title{Improved Lower Bounds for Three Non-Adaptive Bit Probes}
\titlerunning{Improved Lower Bounds for Three Non-Adaptive Bit Probes}
\author{Mirza Galib Anwarul Husain Baig}
{
Indian Institute of Technology Mandi, Himachal Pradesh, India}
{mirza@iitmandi.ac.in}
{}{}

\author{Aman Kumar}
{
Indian Institute of Technology Mandi, Himachal Pradesh, India}
{d24227@students.iitmandi.ac.in}
{}{}

\author{Pawan Kumar Saw}
{
Indian Institute of Technology Mandi, Himachal Pradesh, India}
{d24229@students.iitmandi.ac.in}
{}{}

\author{Vikash Tripathi}
{
Indian Institute of Technology Mandi, Himachal Pradesh, India}
{vikash@iitmandi.ac.in}
{}{}

\authorrunning{M.G.A.H. Baig, A. Kumar, P.K. Saw, and V. Tripathi}

\Copyright{Mirza Galib Anwarul Husain Baig, Aman Kumar, Pawan Kumar Saw, and Vikash Tripathi}
\ccsdesc[100]{Theory of computation~Data compression}
\ccsdesc[100]{Theory of computation~Cell probe models and lower bounds}
\keywords{Set membership, Bit-probe model, Sparse binary strings, Non-adaptive probes}
\funding{This work was supported by the Anusandhan National Research Foundation (ANRF), Government of India, under the Prime Minister Early Career Research Grant (PM ECRG) scheme (Grant/File No. ANRF/ECRG/2025/001133/ENS).}
\DOIPrefix{}
\begin{document}
\maketitle
\begin{abstract}

We study the lossless compression of a binary string
$X\in\{0,1\}^m$ of Hamming weight at most $n$ into a binary
string $Y\in\{0,1\}^s$, such that for every $i\in[m]$,
the original bit $X_i$ can be recovered by probing at most
three predetermined positions of $Y$. Alon and Feige (SODA 2009), Radhakrishnan, Shah, and Shannigrahi (ESA 2010), and
Garg and Radhakrishnan (STACS 2017) established successive three-probe lower bounds.
We treat the exceptional AND--XOR and EXACTLY-ONE decoder classes and, together with
published bounds for the other twenty classes, improve the unrestricted lower bound
from $\Omega(\sqrt m)$ to $\Omega(m^{6/11})$ for every fixed $n\ge11$ and to
$\Omega(m^{3/5})$ for every fixed $n\ge23$.
\end{abstract}
\section{Introduction}\label{sec:intro}
We study the exact compression of a binary string
$X=(X_1,\ldots,X_m)\in\{0,1\}^m$ containing at most $n$ ones.
The goal is to encode $X$ as a shorter string $Y\in\{0,1\}^s$ while
allowing any requested coordinate $X_u$ to be recovered by reading only
three bits of $Y$. In the \emph{non-adaptive bit-probe model}, the three
addresses used for a query are determined by $u$ alone: they cannot
depend on $X$ or on the values obtained from earlier probes. We require
deterministic, error-free answers for all such $X$ and all $u\in[m]$.
The encoder may be computationally unrestricted. The central quantity
$s_N(m,n,3)$ is the minimum possible storage length $s$.
The above problem can equivalently be formulated as the static set
membership problem in the bit-probe model~\cite{BMRV02,GRfull}.
Let $U=[m]$ be a universe of $m$ elements, and let $S\subseteq U$
be a set of size at most $n$. The objective is to store $S$ using
as few bits as possible so that, given any element $u\in U$, we
can determine whether $u\in S$ by probing at most three bits of
the stored representation. The string $X$ is simply the
characteristic vector of $S$, that is, $X_u=1$ if and only if
$u\in S$. The Boolean function applied to the three probed bits
to determine the answer to a membership query is called the
\emph{query function}, or equivalently, the \emph{decoder}.

The restriction on the number of probes imposes a lower bound
on the amount of space required to store a set. To see this,
consider a non-adaptive scheme that uses $s$ bits of storage and
answers each membership query using at most $t$ bit probes.
For each element of the universe, the query algorithm specifies
a sequence of $t$ memory locations and a Boolean function of
$t$ variables. There are at most $s^t$ possible sequences of
memory locations and $2^{2^t}$ possible Boolean functions.
Moreover, no two distinct elements can have both the same
sequence of memory locations and the same query function.
Otherwise, the query algorithm would always return the same
answer for these two elements, even when exactly one of them
belongs to the stored set. Consequently, for $n\ge1$,
$m \le 2^{2^t}s^t$, which implies that $s_N(m,n,t)=\Omega_t(m^{1/t})$.

For two non-adaptive bit probes, Buhrman et al.~\cite{BMRV02}
proved that $s_N(m,n,2)=m$ whenever $n\ge2$. Thus, even when
the set to be stored contains at most two elements, no saving
in space over the characteristic vector representation is
possible. On the other hand, with three non-adaptive bit probes,
it is possible to store sets of size at most $n$ using $o(m)$
bits of space for every fixed $n$~\cite{GR15,GRfull}.
Thus, three is the smallest number of non-adaptive bit probes
for which a sublinear-space scheme exists for every fixed
$n\ge2$. However, the exact space complexity of such schemes
remains unknown.

Alon and Feige~\cite{AF09} proved a lower bound
$\Omega(\sqrt{mn/\log m})$ for $n\ge16\log m$.
Garg and Radhakrishnan~\cite{GR17,GRfull} established
$\Omega(\sqrt{mn})$ for sufficiently large constant $n$ and
classified the ternary Boolean query functions into twenty-two
classes, deriving stronger bounds for twenty of them.
Radhakrishnan, Shah, and Shannigrahi~\cite{RSS10} proved the
general $\Omega(\sqrt m)$ bound already for $n=2$;
the same asymptotic bound appears as Theorem~2 of Dey, Radhakrishnan, and
Velusamy~\cite{DRV20}.

The lower bounds for two-probe schemes are also relevant to our
analysis of certain three-input Boolean functions. In particular,
functions depending on at most two variables can be evaluated
using two non-adaptive probes, while functions representable by
depth-two binary decision trees can be evaluated using two
adaptive probes. For the latter class, Radhakrishnan, Shah, and
Shannigrahi~\cite{RSS10} established an $\Omega(m^{4/7})$
lower bound for $n=2$, and Kesh~\cite{Kesh18} proved an
$\Omega(m^{2/3})$ lower bound for $n=3$. We use these results
for the corresponding decoder classes in the classification
of Garg and Radhakrishnan~\cite{GR17,GRfull}.
These bounds do not, by themselves, apply to arbitrary
three-non-adaptive-probe decoding functions.

\paragraph*{Why it suffices to study a single query function.}\label{fun}
A general non-adaptive scheme may use a different Boolean function
$f_u:\{0,1\}^3\to\{0,1\}$ for each coordinate $u$. As in Garg and
Radhakrishnan~\cite{GR17,GRfull}, this does not prevent a
fixed-function lower-bound analysis. There are only
$2^{2^3}=256$ Boolean functions of three inputs; hence at least
$m/256$ coordinates use the same function $f$. Restrict the source
strings to those supported on these coordinates, and extend each
such string by zeros before using the original encoding. This
produces a correct fixed-$f$ scheme on a universe of size at least
$m/256$ using the same $s$ bits. Thus any uniform polynomial lower
bound for each fixed function yields the same exponent for a scheme
with coordinate-dependent decoding functions. Under permutations
and input complementations, the $256$ functions fall into
$22$ equivalence classes~\cite{GR17,GRfull}; representatives of
each class can be analysed using three probe tables, at only a
constant-factor cost in storage.

The twenty classes addressed by published methods leave two
exceptional decoders: AND--XOR,
$f_{\mathrm{AX}}(a,b,c)=(a\land b)\oplus c$, and EXACTLY-ONE,
$f_{\mathrm{EX1}}(a,b,c)=\mathbf1[a+b+c=1]$.
We prove a lower bound $s_N^{f_{\mathrm{AX}}}(m,n,3)=\Omega(m^{3/5})$
for $n\ge2$ by reducing quartic polynomial tests to cubic tests along
three-edge paths. For EXACTLY-ONE, we force forbidden balanced trades
by finding synchronised rainbow cycles in a properly edge-coloured
projection. For every fixed integer $\ell\ge2$, this yields
$s_N^{f_{\mathrm{EX1}}}(m,n,3)=
\Omega_\ell(m^{2\ell/(3\ell+2)})$ when $n\ge4\ell-1$.
Combining these two arguments with the published twenty-class
estimates gives the following unrestricted result, established in
Section~\ref{sec:combine}.

\begin{theorem}[Uniform lower bounds]\label{thm:intro-main}
For every fixed integer $n\ge15$, every exact three-non-adaptive-bit-probe
encoding of all $m$-bit strings of Hamming weight at most $n$ satisfies
$s_N(m,n,3)=\Omega(m^{4/7})$. For every fixed integer $n\ge23$,
the stronger bound $s_N(m,n,3)=\Omega(m^{3/5})$ holds, even if
coordinates use different decoding functions. More generally, for every
integer $\ell\ge3$ and every fixed $n\ge4\ell-1$,
\[
s_N(m,n,3)=\Omega\bigl(m^{\min\{3/5,\,2\ell/(3\ell+2)\}}\bigr);
\]
for example, $\Omega(m^{6/11})$ for $n\ge11$ and $\Omega(m^{10/17})$ for $n\ge19$.
\end{theorem}

\section{Sparse-string compression in the bit-probe model}\label{sec:model}
We use $[k]=\{1,\ldots,k\}$ for a positive integer $k$, and write
$U=[m]$ for the universe of source coordinates. For a binary
string $X\in\{0,1\}^m$, let $\|X\|_0=|\{i\in[m]:X_i=1\}|$ denote
its Hamming weight, and put
$\mathcal X_{m,n}=\{X\in\{0,1\}^m:\|X\|_0\le n\}$.
An exact, deterministic, non-adaptive $(m,n,s,3)$ scheme is a storage
map $\Phi:\mathcal X_{m,n}\to\{0,1\}^s$ and, for each coordinate
$i\in[m]$, three fixed addresses $a_i,b_i,c_i\in[s]$ and a Boolean
function $f_i$ such that
$X_i=f_i(\Phi(X)_{a_i},\Phi(X)_{b_i},\Phi(X)_{c_i})$
for every allowed string $X$ and coordinate $i$. Repeated addresses
are permitted. We write $s_N^f(m,n,3)$ for the minimum $s$ when
every decoder equals a fixed function $f$. We identify strings with
their supports $S(X)=\{i:X_i=1\}$, and write $\phi(S)$ for the
corresponding stored string.

As explained in Section~\ref{sec:intro}, a common lower bound for every fixed decoder extends to arbitrary decoding functions, with $m$ replaced by $m/256$.

Following Garg and Radhakrishnan~\cite{GR17,GRfull}, two ternary Boolean functions are \emph{input-equivalent} if one is obtained from the other by permuting and complementing input variables. A scheme for one function can be converted into a scheme for the other. Permuting the inputs needs no extra memory, since the probes are only reordered, and complementing some of the inputs needs only the memory together with its bitwise complement. So the space at most doubles, and it does not change if no input or every input is complemented, since then only the memory or only its complement is read. For our lower-bound arguments, we similarly use three formal tables $A,B,C$, evaluating them on identical copies of the actual encoding. In particular, complementing all stored bits transforms EXACTLY-ONE into EXACTLY-TWO without increasing the space.

\section{A lower bound for the AND--XOR query function}
\label{sec:ax}

In this section, we consider three non-adaptive bit-probe
schemes in which the query function for every element of the
universe is given by $f_{\mathrm{AX}}(a,b,c)=(a\land b)\oplus c$. For this query function, the polynomial method of Garg and
Radhakrishnan~\cite{GR17,GRfull} gives a lower bound of
$\Omega(\sqrt{m})$ for sets of size at most two.
We improve this lower bound to $\Omega(m^{3/5})$.
The main idea is to exploit the structure of three-edge paths
in a bipartite graph constructed from the probe locations
to reduce the degree of the polynomials used in the
lower-bound argument from four to three.

\begin{theorem}[AND--XOR lower bound]\label{thm:ax-lower}
Let $m\ge2$.  Every deterministic, zero-error, three-non-adaptive-probe
scheme with universe $[m]=\{1,\ldots,m\}$, fixed decoder
$f_{\mathrm{AX}}(a,b,c)=(a\land b)\oplus c$, and storage size $s$ that
represents every set of size at most two satisfies
$s=\Omega(m^{3/5}).$
The same bound holds if the scheme is required to represent all sets of
size at most $n$, for any $n\ge2$.
\end{theorem}

We build on the polynomial-degree method used by Garg and Radhakrishnan~\cite{GR17,GRfull}, who adapted an argument of Radhakrishnan, Sen, and Venkatesh~\cite{RSV02}. This method associates distinguishing polynomials with stored sets and derives lower bounds by comparing their number with the dimension of a bounded-degree polynomial space. For the AND--XOR decoder, this approach yields an $\Omega(\sqrt{m})$ lower bound using degree-four polynomials for two-element sets. We strengthen this argument by exploiting three-edge paths in the graph of probe locations. These paths provide negative witness queries that allow us to replace many degree-four polynomials by cubic ones. By selecting a suitable family of witnesses, we establish the linear independence of these cubic polynomials, leading to the improved $\Omega(m^{3/5})$ lower bound.

\subsection{The polynomial method and its limitation}
\label{subsec:ax-algebra}

Following the polynomial method of Garg and
Radhakrishnan~\cite{GR17,GRfull}, we represent the
AND--XOR decoder algebraically over $\mathbb F_2$.
Let $\phi(S)\in\{0,1\}^s$ be the encoding of a set
$S\subseteq[m]$ with $|S|\le2$, and let
$a(u),b(u),c(u)\in[s]$ denote the three fixed probe
addresses for $u\in[m]$.

For the analysis, we introduce three disjoint
tables $A,B,C$, each containing a copy of the
original encoding. Thus, the memory assignment
corresponding to $S$ is
$\widehat\phi(S)=(\phi(S),\phi(S),\phi(S))$.
Although these tables contain identical bits,
their locations are treated as distinct formal
variables in the polynomial argument.

Since the AND--XOR decoder is $ab+c$ over
$\mathbb F_2$, the query polynomial associated
with $u$ is
\begin{equation}\label{eq:ax-query}
q_u=A_{a(u)}B_{b(u)}+C_{c(u)}.
\end{equation}
By correctness, for every $S\subseteq[m]$ with
$|S|\le2$ and every $u\in[m]$, we have
\begin{equation}\label{eq:ax-query-evaluation}
q_u(\widehat\phi(S))=\mathbf 1[u\in S].
\end{equation}
The three tables are only a device for polynomial analysis;
the original scheme still stores $s$ bits. A complete
justification, including repeated addresses, is given
below.

\paragraph*{Further explanation of the AND--XOR polynomial method.}\label{app:ax-algebra-background}
This transformation also handles repeated probe addresses.
For example, if $a(u)=b(u)=i$, then $A_i$ and $B_i$ are
distinct formal variables, but on every legitimate assignment
$\widehat\phi(S)$ they have the same value $\phi(S)_i$.
Consequently, the product $A_iB_i$ evaluates to
$\phi(S)_i^2=\phi(S)_i$, as required for binary inputs.
The same reasoning applies when any two or all three
probe addresses coincide.

We emphasise that the three tables are only an analytical
device. The original scheme still stores $s$ bits, while
the polynomial argument takes place in a space of $3s$
formal variables. These variables are treated as
independent when counting polynomial dimensions, but
the resulting identities are evaluated only on legitimate
assignments $\widehat\phi(S)$. Enlarging the ambient
polynomial space can only weaken the dimension bound
and therefore does not invalidate the lower-bound argument.

For a two-element set $F=\{u,v\}$, the product
$Q_F=q_uq_v$ equals one on the encoding of a two-element
set $S$ precisely when $S=F$, and has degree at most four.
The proof below improves this degree bound for many such
pairs by using a negative witness query arising from a
three-edge path. The following lemmas provide the
underlying evaluation and polynomial-dimension arguments.

\begin{lemma}[Distinguishing products]
\label{lem:ax-pair-test}
Let $F=\{u,v\}$ be an arbitrary two-element subset of the
universe $U$, and let $Q_F$ be the polynomial obtained by
taking the product of the query polynomials associated with
the elements $u$ and $v$, that is,
\[
    Q_F=q_uq_v.
\]
Then $Q_F$ distinguishes the memory representation of $F$
from that of every other two-element subset of $U$.
More precisely, for every two-element subset $S\subseteq U$,
we have
\[
    Q_F(\widehat{\phi}(S))=
    \begin{cases}
        1, & \text{if } S=F,\\
        0, & \text{otherwise}.
    \end{cases}
\]
Moreover, the total degree of $Q_F$ is at most four.
\end{lemma}

\begin{proof}
Let $S$ be an arbitrary two-element subset of the universe
$U$, and let $\widehat{\phi}(S)$ denote the memory assignment
corresponding to the stored set $S$.

Recall that the query polynomial associated with an element
$x\in U$ is given by
\[
    q_x=A_{a(x)}B_{b(x)}+C_{c(x)},
\]
where the arithmetic is over $\mathbb{F}_2$. By the
correctness of the scheme, as stated in
\eqref{eq:ax-query-evaluation}, evaluating this polynomial
on the memory assignment $\widehat{\phi}(S)$ gives
\[
    q_x(\widehat{\phi}(S))=
    \begin{cases}
        1, & \text{if } x\in S,\\
        0, & \text{if } x\notin S.
    \end{cases}
\]

Now, consider the polynomial $Q_F$ associated with the
two-element set $F=\{u,v\}$. By definition,
\[
    Q_F(\widehat{\phi}(S))
    =
    q_u(\widehat{\phi}(S))
    q_v(\widehat{\phi}(S)).
\]
We consider the following two cases.

\medskip
\noindent\textbf{Case 1: $S=F$.}
Since $F=\{u,v\}$, both $u$ and $v$ belong to the stored
set $S$. Therefore, by the correctness of the scheme,
\[
    q_u(\widehat{\phi}(S))=1
    \qquad\text{and}\qquad
    q_v(\widehat{\phi}(S))=1.
\]
Consequently,
\[
    Q_F(\widehat{\phi}(S))=1\cdot 1=1.
\]

\medskip
\noindent\textbf{Case 2: $S\ne F$.}
Since both $S$ and $F$ contain exactly two elements and
$S\ne F$, at least one of the elements of $F$ does not
belong to $S$. Without loss of generality, suppose that
$u\notin S$. By the correctness of the scheme, we have
\[
    q_u(\widehat{\phi}(S))=0.
\]
Hence, irrespective of whether $v$ belongs to $S$, we obtain
\[
    Q_F(\widehat{\phi}(S))
    =0\cdot q_v(\widehat{\phi}(S))
    =0.
\]

Thus, among the memory representations of all two-element
subsets of the universe, the polynomial $Q_F$ evaluates
to one only on the memory representation of $F$.

It remains to determine the degree of $Q_F$. Expanding
the product of the two query polynomials, we obtain
\[
\begin{aligned}
    Q_F
    &=
    \bigl(A_{a(u)}B_{b(u)}+C_{c(u)}\bigr)
    \bigl(A_{a(v)}B_{b(v)}+C_{c(v)}\bigr)\\
    &=
    A_{a(u)}B_{b(u)}A_{a(v)}B_{b(v)}\\
    &\quad+
    A_{a(u)}B_{b(u)}C_{c(v)}\\
    &\quad+
    A_{a(v)}B_{b(v)}C_{c(u)}\\
    &\quad+
    C_{c(u)}C_{c(v)}.
\end{aligned}
\]
The first term has degree four, the next two terms have
degree three, and the last term has degree two.
If some of the probe locations coincide, simplifying
the polynomial using the identity $x^2=x$ on Boolean
assignments may further reduce its degree. In any case,
the total degree of $Q_F$ is at most four.
\end{proof}

\begin{lemma}[Linear independence of distinguishing polynomials]
\label{lem:ax-evaluation}
Let $\mathcal{F}$ be a family of two-element subsets of the
universe $U$. Suppose that, for each $F\in\mathcal{F}$,
there exists a polynomial $H_F$ over $\mathbb{F}_2$ in the
$3s$ variables corresponding to the memory locations of the
three tables $A$, $B$, and $C$, such that $H_F$ distinguishes
the memory representation of $F$ from that of every other
set in $\mathcal{F}$. More precisely, for every
$F,S\in\mathcal{F}$, we have
\[
    H_F(\widehat{\phi}(S))=
    \begin{cases}
        1, & \text{if } F=S,\\
        0, & \text{otherwise}.
    \end{cases}
\]
Then the family $\{H_F:F\in\mathcal{F}\}$ is linearly
independent over $\mathbb{F}_2$ as a family of functions
on Boolean assignments. Consequently, any vector space
of Boolean functions containing these polynomials has
dimension at least $|\mathcal{F}|$.
\end{lemma}

\begin{proof}
Suppose, for the sake of contradiction, that the polynomials
in the family $\{H_F:F\in\mathcal{F}\}$ are linearly
dependent. Then at least one polynomial in this family
can be expressed as a linear combination of the remaining
polynomials. In other words, there exists a set
$S\in\mathcal{F}$ such that
\[
    H_S =
    \sum_{\substack{F\in\mathcal{F}\\F\ne S}}
    \lambda_F H_F,
\]
where $\lambda_F\in\mathbb{F}_2$.

Now, consider the memory assignment $\widehat{\phi}(S)$
corresponding to the stored set $S$. Evaluating both sides
of the above equality on this assignment, we obtain
\[
    H_S(\widehat{\phi}(S)) =
    \sum_{\substack{F\in\mathcal{F}\\F\ne S}}
    \lambda_F H_F(\widehat{\phi}(S)).
\]
By the distinguishing property, the polynomial $H_S$
evaluates to one on the memory representation of $S$.
However, every polynomial appearing on the right-hand
side corresponds to a set different from $S$ and hence
evaluates to zero on the same memory representation.
Thus, the left-hand side evaluates to one, whereas the
right-hand side evaluates to zero, a contradiction.

Hence, no polynomial in the family can be expressed as
a linear combination of the remaining polynomials.
Therefore, the family $\{H_F:F\in\mathcal{F}\}$ is
linearly independent over $\mathbb{F}_2$. Since the
family contains $|\mathcal{F}|$ linearly independent
polynomials, any vector space containing these polynomial
functions must have dimension at least $|\mathcal{F}|$.
\end{proof}

\begin{lemma}[Dimension of the space of low-degree Boolean polynomials]
\label{lem:ax-dimension}
Let $x_1,x_2,\ldots,x_N$ be $N$ binary variables, and let
$V_d(N)$ denote the vector space over $\mathbb{F}_2$ consisting
of all Boolean functions that can be represented by polynomials
of degree at most $d$ in these variables. Then
\[
    \dim V_d(N)\le
    \sum_{j=0}^{\min\{d,N\}}\binom{N}{j}
    =:D_d(N).
\]
Consequently, the number of linearly independent polynomial
functions of degree at most $d$ in $N$ binary variables is
at most $D_d(N)$. In particular, for any fixed $d$, this
number is $O_d(N^d)$.
\end{lemma}

\begin{proof}
Consider an arbitrary polynomial of degree at most $d$ in
the variables $x_1,x_2,\ldots,x_N$. Since each variable
takes a value in $\{0,1\}$, we have
\[
    x_i^k=x_i
\]
for every $i\in[N]$ and every integer $k\ge1$.
Thus, whenever a variable appears more than once in a
monomial, we can replace all its occurrences by a single
occurrence without changing the value of the monomial
on any Boolean assignment. For example, the monomial
$x_1^2x_2^3x_3$ can be replaced by $x_1x_2x_3$.

Applying this simplification to every monomial of the
polynomial, we obtain a multilinear polynomial of degree
at most $d$ representing the same Boolean function.
Therefore, every function in $V_d(N)$ can be expressed
as a linear combination of monomials involving at most
$d$ distinct variables.

We now count the number of such monomials. There is
exactly one monomial of degree zero, namely the constant
$1$. There are $N$ monomials of degree one, one for each
variable. Similarly, there are $\binom{N}{2}$ multilinear
monomials of degree two, since each such monomial is
obtained by choosing two distinct variables from the
$N$ available variables. In general, the number of
multilinear monomials of degree $j$ is $\binom{N}{j}$.

Since a multilinear monomial can contain at most $N$
variables, the total number of multilinear monomials
of degree at most $d$ is
\[
    \sum_{j=0}^{\min\{d,N\}}\binom{N}{j}
    =D_d(N).
\]
These monomials form a spanning set for $V_d(N)$.
It follows that
\[
    \dim V_d(N)\le D_d(N).
\]

Finally, since the number of linearly independent vectors
in a vector space cannot exceed its dimension, there can
be at most $D_d(N)$ linearly independent polynomial
functions of degree at most $d$ in $N$ binary variables.
For fixed $d$, we have
\[
    D_d(N)
    \le \sum_{j=0}^{d}N^j
    \le (d+1)N^d
    =O_d(N^d),
\]
which completes the proof.
\end{proof}

We are now in a position to use the above three lemmas to
obtain a lower bound on the space required by a scheme
whose query function is AND--XOR. We first explain how
the polynomial method of Garg and
Radhakrishnan~\cite{GR17,GRfull} yields a lower bound
of $\Omega(\sqrt{m})$.

Recall that the universe $U$ contains $m$ elements.
Consider the family of all two-element subsets of $U$,
denoted by
\[
    \mathcal{F}=\{F\subseteq U:|F|=2\}.
\]
Clearly, the number of sets in this family is
\[
    |\mathcal{F}|=\binom{m}{2}.
\]
For each set $F=\{u,v\}\in\mathcal{F}$, we associate
a polynomial $Q_F$ obtained by taking the product of
the query polynomials corresponding to the elements
$u$ and $v$. Thus,
\[
    Q_F=q_uq_v.
\]
In this way, we obtain a family of $\binom{m}{2}$
polynomials, one corresponding to each two-element
subset of the universe.

By Lemma~\ref{lem:ax-pair-test}, each polynomial $Q_F$
distinguishes the memory representation of $F$ from
that of every other two-element subset of the universe.
In other words, for every $F,S\in\mathcal{F}$, we have
\[
    Q_F(\widehat{\phi}(S))=
    \begin{cases}
        1, & \text{if } F=S,\\
        0, & \text{otherwise}.
    \end{cases}
\]
Therefore, by Lemma~\ref{lem:ax-evaluation}, the
polynomials in the family
$\{Q_F:F\in\mathcal{F}\}$ are linearly independent
over $\mathbb{F}_2$.

We now obtain a lower bound on the dimension of the
vector space containing these polynomials. Recall that
each of the three tables $A$, $B$, and $C$ consists
of $s$ memory locations. Thus, the polynomials $Q_F$
are defined over a total of $3s$ binary variables.
Moreover, by Lemma~\ref{lem:ax-pair-test}, each of
these polynomials has degree at most four. Consequently,
all the polynomials in the family belong to the vector
space $V_4(3s)$.

Since $V_4(3s)$ contains $\binom{m}{2}$ linearly
independent polynomial functions, its dimension must
be at least $\binom{m}{2}$. Hence,
\begin{equation}
    \label{eq:ax-dimension-lower}
    \dim V_4(3s)\ge\binom{m}{2}.
\end{equation}

On the other hand, Lemma~\ref{lem:ax-dimension}
provides an upper bound on the dimension of the same
vector space in terms of the number of variables and
the degree of the polynomials. Applying the lemma
with $N=3s$ and $d=4$, we obtain
\begin{equation}
    \label{eq:ax-dimension-upper}
    \begin{aligned}
        \dim V_4(3s)
        &\le D_4(3s)\\
        &=\sum_{j=0}^{4}\binom{3s}{j}\\
        &=1+3s+\binom{3s}{2}
          +\binom{3s}{3}+\binom{3s}{4}\\
        &=O(s^4).
    \end{aligned}
\end{equation}

Combining the lower bound in
\eqref{eq:ax-dimension-lower} with the upper bound in
\eqref{eq:ax-dimension-upper}, we obtain
\[
    \binom{m}{2}
    \le \dim V_4(3s)
    \le O(s^4).
\]
Since $\binom{m}{2}=m(m-1)/2=\Theta(m^2)$, it follows
that
\[
    m^2=O(s^4).
\]
Taking the fourth root on both sides and rearranging,
we obtain
\[
    s=\Omega(\sqrt{m}).
\]

Thus, the polynomial method of Garg and
Radhakrishnan~\cite{GR17,GRfull} shows that any
three non-adaptive bit-probe scheme with AND--XOR
as its query function requires $\Omega(\sqrt{m})$
bits of storage, even when the scheme is required
to store sets of size at most two.

To improve this bound for two-element sets, we refine
the degree-reduction approach of Garg and
Radhakrishnan~\cite{GR17,GRfull}. We use three-edge paths to construct cubic distinguishing polynomials and select a large family such that each polynomial evaluates to one on its corresponding stored set and zero on every other selected stored set. This guarantees their linear independence. The required graph construction
is developed next.

\subsection{From probe addresses to three-edge paths}
\label{subsec:ax-graphs}

The query polynomial $q_u$ in \eqref{eq:ax-query} has two parts:
the product $A_{a(u)}B_{b(u)}$ determined by its first two probe
addresses and the variable $C_{c(u)}$ determined by its third address.
Queries sharing the first two addresses share the same product.  We
first show that this repetition is limited by correctness.

Let $P=\{(a(u),b(u)):u\in U\}$ be the set of \emph{distinct} ordered
pairs of first-two-probe addresses, and set $p=|P|$.  The first
coordinate of $(a,b)$ always belongs to table $A$, and the second
to table $B$.  For a pair $\pi=(a,b)\in P$, write
$Z_\pi=A_aB_b$; this is an abbreviation for a product, not a new
memory bit.  A query $u$ using the pair $\pi$ therefore has polynomial
$q_u=Z_\pi+C_{c(u)}$.

\begin{figure}[t]
\centering
\begin{tikzpicture}[font=\small,
 pnode/.style={draw,circle,minimum size=8mm,inner sep=1pt},
 cnode/.style={draw,circle,minimum size=8mm,inner sep=1pt}]
 \node[pnode] (p1) at (0,1.5) {$\pi_1$};
 \node[pnode] (p2) at (3,0) {$\pi_2$};
 \node[cnode] (c1) at (3,1.5) {$C_1$};
 \node[cnode] (c2) at (0,0) {$C_2$};
 \draw[thick] (p1)--node[above]{$u_1$}(c1);
 \draw[thick] (c1)--node[right]{$u_2$}(p2);
 \draw[thick] (p2)--node[below]{$u_3$}(c2);
 \draw[thick] (c2)--node[left]{$u_4$}(p1);
 \begin{scope}[xshift=6cm]
  \node[pnode] (p) at (0,.75) {$\pi$};
  \node[cnode] (d1) at (2.6,1.95) {$C_1$};
  \node[cnode] (d2) at (2.6,.75) {$C_2$};
  \node[cnode] (d3) at (2.6,-.45) {$C_3$};
  \draw[thick] (p)--node[above,sloped]{$x_1$}(d1);
  \draw[thick] (p)--node[above]{$x_2$}(d2);
  \draw[thick] (p)--node[below,sloped]{$x_3$}(d3);
 \end{scope}
 \node at (1.5,-1.05) {forbidden cycle};
 \node at (7.3,-1.05) {possible star};
\end{tikzpicture}
\caption{Two configurations of the auxiliary graph $D$.  A cycle
would contradict correctness, while several queries may share a
first-two-probe pair and use different third addresses.}
\label{fig:ax-auxiliary}
\end{figure}
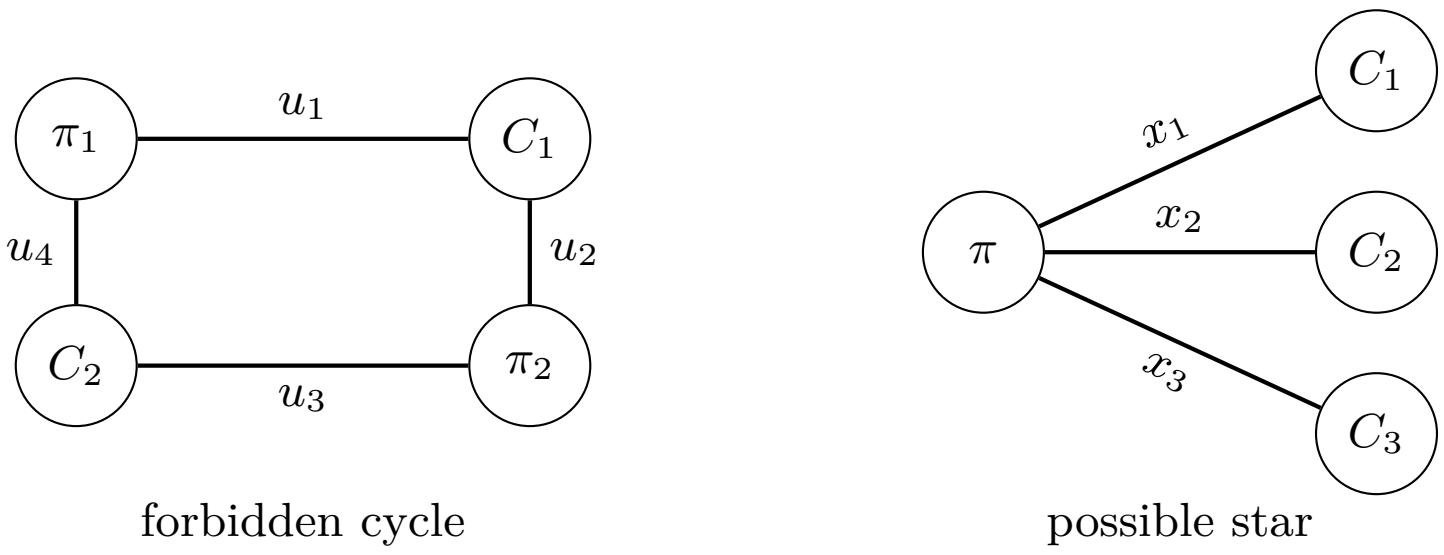

Construct a labelled bipartite multigraph $D$ with left vertex set
$P$ and right vertex set $\{C_1,\ldots,C_s\}$. For each element
$u\in U$, add an edge labelled $u$ from $(a(u),b(u))$ to
$C_{c(u)}$. Thus $D$ has exactly $m$ edges, although several
queries may share their first two addresses. Parallel edges
correspond to queries with identical probe triples.
Figure~\ref{fig:ax-auxiliary} illustrates a cycle and a star.
We next prove that correctness permits only the latter.

\begin{lemma}[The auxiliary forest]\label{lem:ax-forest}
The multigraph $D$ has no cycle, including no pair of parallel edges.
Consequently, $m\le p+s-1$, and hence $p\ge m-s+1$.
\end{lemma}
\begin{proof}[Proof of Lemma~\ref{lem:ax-forest}]
Recall that the auxiliary bipartite multigraph $D$ has
the set $P$ of distinct first-two-probe address pairs
on the left and the third-table locations $C_1,\ldots,C_s$
on the right. Each element $u\in[m]$ corresponds to
an edge joining $\pi(u)=(a(u),b(u))\in P$ to
$C_{c(u)}$. Thus, $D$ has exactly $m$ edges.

We first observe that $D$ cannot contain parallel
edges. Indeed, suppose two distinct elements $u,v$
correspond to edges with the same endpoints. Then
$\pi(u)=\pi(v)$ and $c(u)=c(v)$, so their query
polynomials are identical:
$q_u=q_v$. However, on the encoding of the singleton
set $S=\{u\}$, correctness requires
$q_u(\widehat\phi(S))=1$ and
$q_v(\widehat\phi(S))=0$, a contradiction.
Consequently, $D$ is a simple bipartite graph.

We now prove that $D$ cannot contain a cycle of
length at least four. Suppose, for a contradiction,
that $D$ contains a cycle of length $2k$, where
$k\ge2$. Since $D$ is bipartite, we may write
this cycle as
\[
p_1,c_1,p_2,c_2,\ldots,p_k,c_k,p_1,
\]
where $p_1,\ldots,p_k$ are distinct vertices of
$P$, and $c_1,\ldots,c_k$ are distinct vertices
corresponding to locations in the third table.
Throughout the proof, indices are interpreted
modulo $k$, so $p_{k+1}=p_1$.

For each $i\in[k]$, let $u_i$ denote the query
element corresponding to the cycle edge
$p_i c_i$, and let $v_i$ denote the query element
corresponding to the edge $c_i p_{i+1}$.
Since the cycle has $2k$ distinct edges,
the elements
$u_1,v_1,\ldots,u_k,v_k$ are all distinct.

Recall that the query polynomial associated with
an element $u$ is
\[
q_u=Z_{\pi(u)}+C_{c(u)},
\qquad
Z_{(a,b)}=A_aB_b,
\]
where addition is over $\mathbb F_2$.
By the definition of the cycle edges, we have
\[
q_{u_i}=Z_{p_i}+C_{c_i},
\qquad
q_{v_i}=Z_{p_{i+1}}+C_{c_i}.
\]
Adding these two polynomials eliminates the
third-table variable:
\[
q_{u_i}+q_{v_i}
=Z_{p_i}+Z_{p_{i+1}},
\]
because $C_{c_i}+C_{c_i}=0$ over $\mathbb F_2$.

Now sum these identities over all $i\in[k]$.
We obtain
\[
\begin{aligned}
\sum_{i=1}^{k}(q_{u_i}+q_{v_i})
&=\sum_{i=1}^{k}(Z_{p_i}+Z_{p_{i+1}})\\
&=0.
\end{aligned}
\]
The last equality holds because the indices are
cyclic: each term $Z_{p_i}$ appears exactly
twice, once with index $i$ and once with
index $i-1$, and therefore cancels over
$\mathbb F_2$.

This identity has an important consequence.
It shows that, under \emph{every} assignment
of memory bits, the sum of the query answers
along the cycle must be zero modulo two.
Equivalently, the number of positive query
answers among the $2k$ cycle edges must
always be even. This constraint follows
solely from the cycle structure and the
AND--XOR decoding function.

However, the scheme must correctly represent
every singleton set. In particular, consider
the stored set $S=\{u_1\}$. Since all the
cycle-edge labels are distinct, correctness
requires
\[
q_{u_1}(\widehat\phi(S))=1
\]
and
\[
q_{u_i}(\widehat\phi(S))=0
\quad (2\le i\le k),
\qquad
q_{v_i}(\widehat\phi(S))=0
\quad (1\le i\le k).
\]
Thus, exactly one query corresponding to an
edge of the cycle must return one. Consequently,
\[
\sum_{i=1}^{k}
\bigl(q_{u_i}(\widehat\phi(S))
     +q_{v_i}(\widehat\phi(S))\bigr)=1,
\]
contradicting the identity established above,
which requires this sum to be zero.

Therefore, $D$ contains no cycle of length
at least four. Together with the absence
of parallel edges, this proves that $D$
is a forest.

Finally, $D$ has $p=|P|$ left vertices,
at most $s$ right vertices, and exactly
$m$ edges. Since a forest with $v$ vertices
has at most $v-1$ edges, we conclude that
\[
m\le p+s-1.
\]
Equivalently, $p\ge m-s+1$, as required.
\end{proof}

The forest bound is a \emph{lower} bound on the number $p$ of
distinct first-two-probe pairs: unless the storage is already large,
nearly all $m$ query labels use different pairs.  We now turn those
pairs into edges of a simple graph, where three-edge paths can be
counted.  Let $G$ be the bipartite graph with left vertex set
$\{A_1,\ldots,A_s\}$ and right vertex set
$\{B_1,\ldots,B_s\}$.  For every $\pi=(a,b)\in P$, choose one
universe element $u$ with $(a(u),b(u))=\pi$, put the edge $A_aB_b$
in $G$, and label that edge by $u$.  Different address pairs give
different edges, so $G$ is simple.  Write $L\subseteq U$ for the set
of the chosen query labels.  The correspondence $\pi\leftrightarrow
A_aB_b$ is a bijection, and hence
\begin{equation}\label{eq:ax-projection}
 |V(G)|\le2s,\qquad |E(G)|=|L|=|P|=p\ge m-s+1.
\end{equation}
The same number $p$ thus counts left vertices of $D$ and edges of $G$.
The graph $D$ retains all $m$ query labels, whereas $G$ retains just
one label for each first-two-address pair; by
Lemma~\ref{lem:ax-forest}, at most $s-1$ labels have been omitted
from $G$.  The original scheme must still answer these omitted
queries correctly, although they will not be needed in the rest of
the argument.

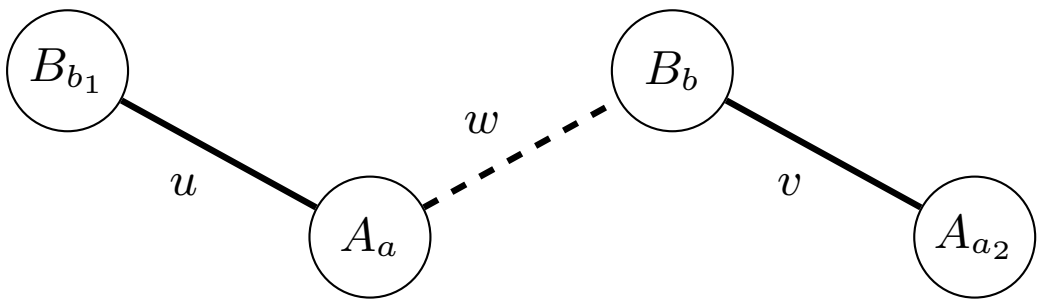
\begin{figure}[t]
\centering
\begin{tikzpicture}[font=\small,
 anode/.style={circle,draw,minimum size=8mm,inner sep=1pt},
 bnode/.style={circle,draw,minimum size=8mm,inner sep=1pt}]
 \node[bnode] (b1) at (0,1.1) {$B_{b_1}$};
 \node[anode] (a) at (2,0) {$A_a$};
 \node[bnode] (b) at (4,1.1) {$B_b$};
 \node[anode] (a2) at (6,0) {$A_{a_2}$};
 \draw[very thick] (b1)--node[below left]{$u$}(a);
 \draw[very thick,dashed] (a)--node[above left]{$w$}(b);
 \draw[very thick] (b)--node[below left]{$v$}(a2);
\end{tikzpicture}
\caption{A three-edge path in the simple graph $G$.  Its outer
labels $u,v$ form the trapped pair $F=\{u,v\}$, and its middle
label $w$ is one possible witness.}
\label{fig:ax-path}
\end{figure}

A \emph{three-edge path} in $G$ as shown in Figure~\ref{fig:ax-path} is a path on four distinct vertices.
Write one such path as
$B_{b_1}-A_a-B_b-A_{a_2}$, with $a\ne a_2$ and $b_1\ne b$,
and denote the labels of its consecutive edges by $u,w,v$.
Thus $u$ labels the edge $A_aB_{b_1}$, $w$ labels $A_aB_b$, and $v$
labels $A_{a_2}B_b$.  We call the unordered pair of endpoint labels
$F=\{u,v\}$ a \emph{trapped pair}, and the middle label $w$ a
\emph{witness} for it.  The endpoint edges have no common vertex,
and all three labels are distinct.  A fixed trapped pair has at most
two witnesses, because the only possible middle edges are the two
cross edges joining an endpoint of one edge to an endpoint of the
other.  Both cross edges may exist; later we will fix \emph{one}
witness for each trapped pair and use only that witness.

We need many different trapped pairs, rather than many paths that
might repeatedly count the same pair.  For a graph $H$ and a vertex
$x$, let $\deg_H(x)$ denote the number of edges of $H$ incident with $x$.

\begin{lemma}[Many distinct trapped pairs]
\label{lem:ax-trapped}
Let $G$ be the bipartite graph constructed above, with
$p=|E(G)|$. If $p\ge 8s$, then the number of distinct
trapped pairs in $G$ is at least $\frac{p^3}{256s^2}$.

\end{lemma}

\begin{proof}
Recall that a trapped pair consists of two elements of the
universe that appear as the labels of the two outer edges
of a three-edge path in $G$. Our first objective is to obtain
a lower bound on the number of three-edge paths in $G$.
We will then bound the number of three-edge paths that can
give rise to the same trapped pair.

\medskip
\noindent\textbf{Step 1. Finding a subgraph with sufficiently
large minimum degree.}

Recall that $G$ contains at most $2s$ vertices and exactly
$p$ edges. Although the average degree of $G$ is at least
$p/s$, some of its vertices may have very small degree.
Such vertices may contribute very few three-edge paths.
We therefore first show that we can remove vertices of
small degree while retaining at least half of the edges
of $G$. Let $\tau=\frac{p}{4s}$. Since $p\ge 8s$, we have $\tau\ge 2$.

Starting with $G$, we repeatedly perform the following
operation. If there exists a vertex whose degree in the
current graph is strictly less than $\tau$, we delete
that vertex together with all the edges incident with it.
We continue this process until every remaining vertex
has degree at least $\tau$. Let $G'$ denote the graph
obtained at the end of this process.

Observe that deleting a vertex may decrease the degrees
of its neighbours. Consequently, a vertex whose degree
was initially at least $\tau$ may become eligible for
deletion at a later stage. For this reason, we consider
the degree of a vertex at the time of its deletion.

Suppose that the vertices deleted during this process,
in the order of their deletion, are
$v_1,v_2,\ldots,v_t$. Let $G_i$ denote the graph
immediately before the deletion of $v_i$. By our
deletion rule, we have
\[
    \deg_{G_i}(v_i)<\tau
    \qquad\text{for every }i\in[t].
\]
Furthermore, since $G$ contains at most $2s$ vertices,
we have $t\le 2s$.

Each deleted edge is counted exactly once, namely when
the first of its two endpoints is deleted. Therefore,
the total number of edges deleted during this process
is bounded above by
\[
\begin{aligned}
    |E(G)|-|E(G')|
    &=\sum_{i=1}^{t}\deg_{G_i}(v_i)\\
    &\le t\tau\\
    &\le 2s\tau\\
    &=2s\cdot\frac{p}{4s}\\
    &=\frac{p}{2}.
\end{aligned}
\]
It follows that the number of edges remaining in $G'$
is at least
\[
    |E(G')|\ge p-\frac{p}{2}=\frac{p}{2}.
\]
In particular, $G'$ is nonempty. Moreover, by the
termination condition of the deletion process, every
vertex of $G'$ has degree at least $\tau$.

Thus, we have obtained a subgraph $G'$ of $G$ satisfying
the following two properties:
\begin{enumerate}
    \item $G'$ contains at least $p/2$ edges.
    \item Every vertex of $G'$ has degree at least
    $p/(4s)$.
\end{enumerate}

\medskip
\noindent\textbf{Step 2. Counting the number of three-edge
paths in $G'$.}

Consider an arbitrary edge $A_aB_b$ of $G'$, and let
$w$ be its label. We count the number of three-edge
paths in $G'$ in which the edge labelled $w$ appears
as the middle edge.

To construct such a path, we need to choose two
additional edges, one incident with $A_a$ and the
other incident with $B_b$, both different from the
edge $A_aB_b$.

Since the degree of $A_a$ in $G'$ is at least $\tau$,
there are at least
\[
    \deg_{G'}(A_a)-1\ge \tau-1
\]
choices for an edge incident with $A_a$ other than
$A_aB_b$. Let $A_aB_{b_1}$ be one such edge, and
let $u$ be its label. Clearly, $b_1\ne b$.

Similarly, since the degree of $B_b$ in $G'$ is at
least $\tau$, there are at least
\[
    \deg_{G'}(B_b)-1\ge \tau-1
\]
choices for an edge incident with $B_b$ other than
$A_aB_b$. Let $A_{a_2}B_b$ be one such edge, and
let $v$ be its label. Clearly, $a_2\ne a$.

Together, the three chosen edges form the path
\[
    B_{b_1}
    \xrightarrow{\;u\;}
    A_a
    \xrightarrow{\;w\;}
    B_b
    \xrightarrow{\;v\;}
    A_{a_2}.
\]
To see that this is indeed a three-edge path, observe
that $A_a\ne A_{a_2}$ and $B_{b_1}\ne B_b$. Furthermore,
since $G'$ is bipartite, no vertex belonging to table
$A$ can coincide with a vertex belonging to table $B$.
Thus, all four vertices appearing in the above path
are distinct.

For each choice of the edge labelled $u$, we can
independently choose any of the available edges
labelled $v$. Therefore, the number of distinct
three-edge paths having $A_aB_b$ as their middle
edge is
\[
\begin{aligned}
    &\bigl(\deg_{G'}(A_a)-1\bigr)
     \bigl(\deg_{G'}(B_b)-1\bigr)\\
    &\qquad\ge(\tau-1)^2.
\end{aligned}
\]

The above argument applies to every edge of $G'$.
Moreover, every three-edge path has a unique middle
edge. Hence, summing over all possible choices of
the middle edge counts each three-edge path exactly
once, where a path and its reverse are regarded as
the same path.

Let $\mathcal{P}$ denote the family of all three-edge
paths in $G'$. Since $G'$ contains at least $p/2$
edges, we obtain
\[
\begin{aligned}
    |\mathcal{P}|
    &=\sum_{A_aB_b\in E(G')}
      \bigl(\deg_{G'}(A_a)-1\bigr)
      \bigl(\deg_{G'}(B_b)-1\bigr)\\
    &\ge |E(G')|(\tau-1)^2\\
    &\ge \frac{p}{2}(\tau-1)^2.
\end{aligned}
\]
Recall that $\tau\ge2$. Consequently,
\[
    \tau-1\ge\frac{\tau}{2}.
\]
Substituting this inequality in the above bound and
using $\tau=p/(4s)$, we obtain
\[
\begin{aligned}
    |\mathcal{P}|
    &\ge \frac{p}{2}
         \left(\frac{\tau}{2}\right)^2\\
    &=\frac{p}{8}\tau^2\\
    &=\frac{p}{8}
      \left(\frac{p}{4s}\right)^2\\
    &=\frac{p^3}{128s^2}.
\end{aligned}
\]

\medskip
\noindent\textbf{Step 3. Counting the number of distinct
trapped pairs.}

Each three-edge path in $\mathcal{P}$ gives rise to
a trapped pair consisting of the labels of its two
outer edges. However, two different three-edge paths
may give rise to the same trapped pair. We therefore
need to determine the maximum number of three-edge
paths that can correspond to a fixed trapped pair.

Consider an arbitrary trapped pair $F=\{u,v\}$
arising from a path in $\mathcal{P}$. Suppose that
the edges labelled $u$ and $v$ are
$A_aB_{b_1}$ and $A_{a_2}B_b$, respectively, where
$a\ne a_2$ and $b_1\ne b$.

For these two edges to appear as the outer edges of
a three-edge path, the middle edge must join an
endpoint of the edge labelled $u$ to an endpoint
of the edge labelled $v$. Since $G'$ is bipartite,
there are only two possibilities for the middle edge:
\[
    A_aB_b
    \qquad\text{or}\qquad
    A_{a_2}B_{b_1}.
\]
If both these edges are present in $G'$, then the
following two distinct three-edge paths give rise
to the same trapped pair $\{u,v\}$:
\[
\begin{aligned}
    &B_{b_1}-A_a-B_b-A_{a_2},\\
    &A_a-B_{b_1}-A_{a_2}-B_b.
\end{aligned}
\]
Since $G'$ is a simple graph, there is at most one
edge between any two vertices. Hence, no trapped pair
can arise from more than two distinct three-edge paths.

Let $\mathcal{F}'$ denote the family of distinct
trapped pairs arising from the three-edge paths in
$G'$. It follows that
\[
    |\mathcal{P}|\le 2|\mathcal{F}'|.
\]
Consequently,
\[
\begin{aligned}
    |\mathcal{F}'|
    &\ge \frac{|\mathcal{P}|}{2}\\
    &\ge \frac{1}{2}\cdot\frac{p^3}{128s^2}\\
    &=\frac{p^3}{256s^2}.
\end{aligned}
\]

Finally, since $G'$ is a subgraph of $G$, every
three-edge path in $G'$ is also a three-edge path
in $G$. Therefore, every trapped pair in
$\mathcal{F}'$ is also a trapped pair in $G$.
Hence, $G$ contains at least
$p^3/(256s^2)$ distinct trapped pairs, as required.
\end{proof}

\subsection{Cubic tests, compatible witnesses, and the dimension bound}
\label{subsec:ax-cubic}

Recall that, for every two-element set $F=\{u,v\}$, the polynomial
$Q_F=q_uq_v$ distinguishes the encoding of $F$ from the encodings
of all other two-element sets. However, $Q_F$ may have degree four.
To strengthen the dimension argument, we seek a large family of
pairs for which these degree-four polynomials can be replaced by
polynomials of degree at most three without losing their
distinguishing property.

The three-edge paths in $G$ provide the required algebraic
structure. Let $\mathcal F$ denote the family of all distinct
trapped pairs in $G$. Recall that a trapped pair consists of the
two disjoint endpoint edges of a three-edge path, while the
middle edge is called its witness. A trapped pair may have
two possible witnesses. For each $F\in\mathcal F$, choose and
fix one of them, denoted by $w(F)$. This choice is made
independently of the stored set and remains fixed throughout
the argument. Only the chosen witness is used in the
polynomial associated with $F$.

Fix $F=\{u,v\}\in\mathcal F$ and write $w=w(F)$.
Using the notation of Figure~\ref{fig:ax-path}, the three
edges have endpoint pairs
$u=(a,b_1)$, $w=(a,b)$ and $v=(a_2,b)$.
For $x\in\{u,v,w\}$, abbreviate the third-table variable
$C_{c(x)}$ by $z_x$. The corresponding query polynomials are
$q_u=A_aB_{b_1}+z_u$, $q_w=A_aB_b+z_w$, and
$q_v=A_{a_2}B_b+z_v$. Expanding the product of the
two endpoint queries gives
\begin{equation}\label{eq:ax-quartic}
\begin{aligned}
Q_F=q_uq_v
={}&A_aA_{a_2}B_{b_1}B_b+A_aB_{b_1}z_v\\
 &+A_{a_2}B_bz_u+z_uz_v.
\end{aligned}
\end{equation}

The first term has degree four, whereas all the remaining
terms have degree at most three. Moreover, the degree-four
term can be written as
$A_{a_2}B_{b_1}(A_aB_b)$, and the factor $A_aB_b$
also appears in the middle query polynomial
$q_w=A_aB_b+z_w$. This suggests adding the polynomial
$A_{a_2}B_{b_1}q_w$ to $Q_F$: over $\mathbb F_2$,
the two degree-four terms will cancel.

We therefore \emph{define}
\begin{equation}\label{eq:ax-cubic-definition}
R_F:=q_uq_v+A_{a_2}B_{b_1}q_w.
\end{equation}
This definition is purely algebraic and does not assume
that $w$ is absent from the stored set or that $q_w=0$.
Indeed, expanding the right-hand side produces two copies of
$A_aA_{a_2}B_{b_1}B_b$, one from $q_uq_v$ and one from
$A_{a_2}B_{b_1}q_w$; these cancel over $\mathbb F_2$.
Consequently,
\begin{equation}\label{eq:ax-cubic-polynomial}
\begin{aligned}
R_F={}&A_{a_2}B_{b_1}z_w+A_aB_{b_1}z_v\\
     &+A_{a_2}B_bz_u+z_uz_v.
\end{aligned}
\end{equation}
Thus $R_F$ is a well-defined polynomial of degree at
most three, regardless of the stored set.

The role of the negative witness arises when we compare
the values of $R_F$ and $Q_F$ on actual memory
representations. By \eqref{eq:ax-cubic-definition},
the two polynomials differ by the term
$A_{a_2}B_{b_1}q_w$. If the chosen witness $w$
is not stored, correctness forces its query answer
to be zero, and this additional term vanishes.
Hence $R_F$ and $Q_F$ agree on every such encoding.
Lemma~\ref{lem:ax-distinguish}, with its detailed proof
below, formalises this
\emph{cubic distinguishing property}: for a stored set $S$ of size
at most two with $w(F)\notin S$, the cubic test $R_F$ is one
precisely when $S=F$.  Notice that the fixed witness is required to
be negative only at the evaluation stage; the cubic polynomial itself
was defined without this assumption.

\paragraph*{The cubic distinguishing property.}\label{app-proof-lem-ax-distinguish}
Here we establish the cubic distinguishing property used in the
AND--XOR proof.  The important distinction is between defining a
cubic polynomial, which is valid for every formal memory assignment,
and proving that this polynomial distinguishes stored sets, for which
the chosen witness must be negative.

\begin{lemma}[The cubic distinguishing property]
\label{lem:ax-distinguish}
Let $F=\{u,v\}\in\mathcal F$ be a trapped pair with its fixed
witness $w=w(F)$.  Let $R_F$ be the polynomial defined in
\eqref{eq:ax-cubic-definition}.  Then $R_F$ has degree at most three.
For every stored set $S\subseteq U$ with $|S|\le2$ and $w\notin S$,
we have $R_F(\widehat\phi(S))=\mathbf1[S=F]$.
\end{lemma}

\begin{proof}
We recall the three-edge path that supplies the witness.  Its
endpoint edges have labels $u$ and $v$, and its middle edge has
label $w$.  Orient the path so that the first two probe addresses
are $(a,b_1)$ for $u$, $(a,b)$ for $w$, and $(a_2,b)$ for $v$.
The four vertices of the path are distinct, so $a\ne a_2$ and
$b\ne b_1$.  For $x\in\{u,v,w\}$ write $z_x=C_{c(x)}$.
The query polynomials over $\mathbb F_2$ are consequently
$q_u=A_aB_{b_1}+z_u$, $q_w=A_aB_b+z_w$, and
$q_v=A_{a_2}B_b+z_v$.

First consider the usual distinguishing product.  Multiplication
in $\mathbb F_2$ yields
\begin{align*}
q_uq_v={}&A_aA_{a_2}B_{b_1}B_b+A_aB_{b_1}z_v\\
 &+A_{a_2}B_bz_u+z_uz_v.
\end{align*}
Only the first monomial has degree four.  It can also be written
$A_{a_2}B_{b_1}(A_aB_b)$, and $A_aB_b$ is the quadratic
term of the middle query polynomial.  We therefore define
$R_F:=q_uq_v+A_{a_2}B_{b_1}q_w$, as in \eqref{eq:ax-cubic-definition}.
Substituting the formula for $q_w$ gives
\begin{align*}
R_F={}&A_aA_{a_2}B_{b_1}B_b+A_aB_{b_1}z_v\\
 &+A_{a_2}B_bz_u+z_uz_v\\
 &+A_aA_{a_2}B_{b_1}B_b+A_{a_2}B_{b_1}z_w.
\end{align*}
The quartic monomial occurs exactly twice.  As the field has
characteristic two, these two occurrences cancel without any
assumption on the values of the memory variables.  What remains is
\begin{align*}
R_F={}&A_{a_2}B_{b_1}z_w+A_aB_{b_1}z_v\\
 &+A_{a_2}B_bz_u+z_uz_v.
\end{align*}
Every monomial has degree at most three.  In particular,
$R_F$ is cubic for \emph{all} assignments, including assignments
where the middle query evaluates to one.

Second, we use correctness to establish the distinguishing
property on the relevant encodings.  The algebraic definition
implies the exact identity
\begin{equation}\label{eq:ax-witness-identity}
q_uq_v+R_F=A_{a_2}B_{b_1}q_w.
\end{equation}
Now let $S$ be any stored set of at most two elements not containing
$w$.  By correctness of the membership scheme,
$q_w(\widehat\phi(S))=0$.  Evaluating the identity at
$\widehat\phi(S)$ therefore removes the term on the right,
and we obtain
\[
R_F(\widehat\phi(S))=
q_u(\widehat\phi(S))q_v(\widehat\phi(S)).
\]
The two factors are respectively $\mathbf1[u\in S]$ and
$\mathbf1[v\in S]$ by \eqref{eq:ax-query-evaluation}.
Their product is one if and only if both $u$ and $v$ belong to $S$.
Because $F=\{u,v\}$ has two distinct elements and $|S|\le2$,
this happens if and only if $S=F$.  Thus the required evaluation
holds for every $S$ with $w\notin S$.

Finally, if the trapped pair has a second possible witness, nothing
changes: the polynomial $R_F$ was defined using the \emph{fixed}
witness $w(F)$ only.  This explains why the later selection step
places just that witness in $T$ and does not restrict a second one.
\end{proof}

A cubic test for $F$ does not automatically reject another pair $F'$:
its fixed witness might belong to that other stored pair. To obtain linearly independent tests, we therefore
separate the chosen witnesses of a large family from \emph{all} its
endpoint labels. This is the purpose of the next selection step.

Recall that $L\subseteq U$ is the set of query
labels retained as edges of $G$, with $|L|=p$.
For a subset $T\subseteq L$, call a trapped
pair $F=\{u,v\}\in\mathcal F$
\emph{compatible with $T$} if
$u,v\notin T$ and $w(F)\in T$.
Let
$\mathcal F_T=\{F\in\mathcal F:F\text{ is compatible with }T\}$.
The set $T$ is a collection of universe-element
labels, not a set of memory locations or a
stored set.

If $F,F'\in\mathcal F_T$, then $w(F)\in T$ while
$F'\cap T=\varnothing$, so $w(F)\notin F'$ and the
cubic distinguishing lemma applies on $\widehat\phi(F')$.
A second possible witness of $F$ is irrelevant, since $R_F$ uses
only the fixed witness $w(F)$. We still need many compatible pairs;
the next averaging argument preserves a constant fraction.

\begin{lemma}[Simultaneous witness separation]
\label{lem:ax-selection}
If $p=|E(G)|\ge8s$, there is a set $T\subseteq L$ such that
$|\mathcal F_T|\ge p^3/(2048s^2)$.
\end{lemma}
\begin{proof}[Proof of Lemma~\ref{lem:ax-selection}]
Recall that $L$ is the set of query labels corresponding
to the edges of the bipartite graph $G$, with $|L|=p$.
Let $\mathcal F$ denote the family of all distinct
trapped pairs in $G$, and put $K=|\mathcal F|$.
By Lemma~\ref{lem:ax-trapped}, we have
\[
K\ge \frac{p^3}{256s^2}.
\]

For every trapped pair $F=\{u,v\}\in\mathcal F$,
we have already chosen and fixed one witness $w(F)$.
Recall that $u$ and $v$ label the two endpoint edges
of a three-edge path, while $w(F)$ labels its middle
edge. Consequently, $u,v,w(F)$ are three distinct
elements of $L$.

Our objective is to find a subset $T\subseteq L$
such that many trapped pairs have both their
endpoint labels outside $T$ and their chosen
witness labels inside $T$. More precisely, a
trapped pair $F=\{u,v\}$ is compatible with $T$
if
\[
u,v\notin T
\qquad\text{and}\qquad
w(F)\in T.
\]
We write $\mathcal F_T$ for the family of all
trapped pairs compatible with $T$.

We count the number of pairs $(F,T)$ such that
$F\in\mathcal F$ and $F$ is compatible with
$T\subseteq L$. We perform this counting in two ways.

First, fix an arbitrary trapped pair
$F=\{u,v\}\in\mathcal F$. For $F$ to be compatible
with $T$, the membership of the three distinct
labels $u,v,w(F)$ is completely determined:
$u$ and $v$ must be excluded from $T$, whereas
$w(F)$ must be included.

Since $L$ contains $p$ labels, the membership
of the remaining $p-3$ labels is unrestricted.
Each of these labels may independently be
included in or excluded from $T$. Therefore,
there are exactly $2^{p-3}$ subsets $T\subseteq L$
with which the fixed trapped pair $F$ is compatible.

Notice that a trapped pair may admit two different
middle-edge witnesses. This causes no difficulty,
because we have fixed only one witness $w(F)$
for each trapped pair. The compatibility condition
depends solely on this chosen witness; the other
possible witness, if it exists, may belong to
$T$ or lie outside $T$.

Since the above argument applies to every one
of the $K$ trapped pairs, the total number of
compatible pairs $(F,T)$ is exactly
\[
K\,2^{p-3}.
\]

On the other hand, fix a subset $T\subseteq L$.
By definition, exactly $|\mathcal F_T|$ trapped
pairs are compatible with $T$. Hence, counting
the same pairs $(F,T)$ by first choosing $T$,
we obtain
\[
\sum_{T\subseteq L}|\mathcal F_T|
=K\,2^{p-3}.
\]

There are exactly $2^p$ subsets of $L$.
Consequently, the average value of
$|\mathcal F_T|$, taken over all subsets
$T\subseteq L$, is
\[
\frac{1}{2^p}
\sum_{T\subseteq L}|\mathcal F_T|
=
\frac{K\,2^{p-3}}{2^p}
=\frac K8.
\]

Therefore, at least one subset $T\subseteq L$
must satisfy $|\mathcal F_T|\ge K/8$;
otherwise, every subset would have fewer
than $K/8$ compatible trapped pairs,
contradicting the computed average.

Finally, applying Lemma~\ref{lem:ax-trapped},
we obtain
\[
|\mathcal F_T|
\ge \frac K8
\ge \frac{p^3}{2048s^2}.
\]
This establishes the required bound.
\end{proof}

The separation lemma provides the precise condition needed to
recover the identity evaluations from the degree-four tests, this
time using degree-three polynomials.

\begin{lemma}[Independence of the cubic tests]
\label{lem:ax-independent}
Fix a set $T\subseteq L$ as in Lemma~\ref{lem:ax-selection}.
The family $\{R_F:F\in\mathcal F_T\}$ is linearly independent over
$\mathbb F_2$ as functions on Boolean memory assignments.
\end{lemma}
\begin{proof}[Proof of Lemma~\ref{lem:ax-independent}]
Take any $F,F'\in\mathcal F_T$.  By compatibility,
$w(F)\in T$ but $F'\cap T=\varnothing$, so $w(F)\notin F'$.
Lemma~\ref{lem:ax-distinguish} applied to the stored set $F'$ gives
\begin{equation}\label{eq:ax-selected-evaluation}
 R_F(\widehat\phi(F'))=
 \begin{cases}1,&F=F',\\0,&F\ne F'.\end{cases}
\end{equation}
The assignments $\widehat\phi(F')$, indexed by $F'\in\mathcal F_T$,
and the polynomials $R_F$ therefore satisfy the evaluation criterion,
Lemma~\ref{lem:ax-evaluation}.  Explicitly, if
$\sum_{F\in\mathcal F_T}\lambda_FR_F=0$, evaluating at
$\widehat\phi(F')$ leaves only $\lambda_{F'}$, which must be zero.
Since $F'$ is arbitrary, all the coefficients vanish.
\end{proof}

We now have the two quantities that the degree method compares:
Lemma~\ref{lem:ax-selection} supplies many cubic tests, and
Lemma~\ref{lem:ax-independent} ensures that these tests are independent.
Their number cannot exceed the dimension of the space of cubic
polynomials in $3s$ variables.  This completes the proof.

\begin{proof}[Proof of Theorem~\ref{thm:ax-lower}]
By Lemma~\ref{lem:ax-forest} and \eqref{eq:ax-projection},
$m\le p+s-1$.  If $p<8s$, then $m<9s$, and hence
$s>m/9\ge m^{3/5}/9$ for $m\ge1$.  Assume $p\ge8s$.
Lemmas~\ref{lem:ax-selection} and~\ref{lem:ax-independent} give at
least $p^3/(2048s^2)$ independent polynomial functions of degree
at most three in the $3s$ formal memory variables.  Applying
Lemma~\ref{lem:ax-dimension} with $N=3s$ and $d=3$ yields
\begin{equation}\label{eq:ax-final-dimension}
 \frac{p^3}{2048s^2}\le D_3(3s)
 =1+3s+\binom{3s}{2}+\binom{3s}{3}=O(s^3).
\end{equation}
It follows that $p^3=O(s^5)$ and thus $p=O(s^{5/3})$.
Combining this upper bound with $m\le p+s-1$ gives
$m=O(s^{5/3})$, since $s\le s^{5/3}$ for $s\ge1$.
Rearranging proves $s=\Omega(m^{3/5})$.  Only the correctness
requirements for sets of size at most two were used, so the
same lower bound applies to every capacity $n\ge2$.
\end{proof}

\begin{remark}[Relation to the degree method]
The use of polynomial representations, distinguishing products,
linear independence, and dimension counting is standard in bit-probe
lower bounds; see Radhakrishnan, Sen, and Venkatesh~\cite{RSV02} and Garg and
Radhakrishnan~\cite{GRfull}.
The additional step here is to use negative middle queries along
three-edge paths to replace many quartic distinguishing tests by
cubic ones, with a witness-selection argument ensuring their
simultaneous correctness on a selected family of encodings.
\end{remark}

\section{The EXACTLY-ONE decoder: from short cycles to balanced trades}
\label{sec:ex}

We now study the fixed query function that returns one precisely when
exactly one of its three input bits is one.  Unlike the AND--XOR decoder,
this function does not give an immediate algebraic substitution that
reduces the degree of a product of query polynomials.  Instead, the key
property is an exact counting rule: \emph{every positive query sees
exactly one memory bit equal to one}.  Consequently, if two families
of queries use each memory location equally often, the sums of their
three input bits must agree under every memory assignment.  We will
show that a scheme with more than $C_\ell s^{3/2+1/\ell}$ queries, for a
constant $C_\ell$ depending only on $\ell$, contains two such
families, and that correctness makes their sums disagree.

We first exclude short auxiliary cycles, which lets us discard few
queries and obtain a linear hypergraph. Its properly edge-coloured
projection then contains two synchronised cycles, whose alternating
edges produce the forbidden balanced trade.

Fix an integer $\ell\ge2$.  Our aim is to bound the storage needed
to represent all sets of size at most $4\ell-1$.  The implied constants
in $O_\ell(\cdot)$ and $\Omega_\ell(\cdot)$ may depend on $\ell$ but
not on the universe size or storage size.

\begin{theorem}[EXACTLY-ONE lower bound]\label{thm:exact}
For every integer $\ell\ge2$, there is a constant $C_\ell>0$ such
that a deterministic, zero-error, three-non-adaptive-probe
EXACTLY-ONE scheme with storage size $s$, universe size $m$, and
correct answers for all stored sets of size at most $4\ell-1$ must
satisfy
$m\le C_\ell s^{3/2+1/\ell}$.
In particular, if $\sn^{f_{\mathrm{EX1}}}(m,n,3)$ denotes the minimum
number of memory bits for such a scheme on an $m$-element universe
with at most $n$ stored elements, then
$\sn^{f_{\mathrm{EX1}}}(m,4\ell-1,3) =\Omega_\ell\bigl(m^{2\ell/(3\ell+2)}\bigr).$
The same bound holds for every $n\ge4\ell-1$.
\end{theorem}

\subsection{The query hypergraph and the obstruction we seek}
\label{subsec:ex-model}

For each stored set $S\subseteq[m]$ with $|S|\le n$, the scheme
stores $\phi(S)\in\{0,1\}^s$. We again analyse three labelled
copies $A,B,C$, each containing $s$ positions, with the same
contents on each actual encoding. Query $u$ probes the triple
$e_u=(A_{a(u)},B_{b(u)},C_{c(u)})$, giving a
three-partite, three-uniform hypergraph $\mathcal H$.
For a Boolean vertex assignment $Y$, a query edge
$e=\{x,y,z\}$ is positive precisely when the \emph{integer}
sum $Y_x+Y_y+Y_z$ equals one. Correctness says
\begin{equation}\label{eq:ex-correct}
 f_{\mathrm{EX1}}(Y(S);e_u)=\mathbf1[u\in S].
\end{equation}
Call a labelled hypergraph \emph{$n$-representable} if every
set of at most $n$ query labels is exactly its positive-query
set under some Boolean vertex assignment. Every correct
scheme gives such a hypergraph; allowing arbitrary assignments
to the three copies only strengthens the impossibility claim.

\begin{observation}[Distinct queries have distinct triples]
\label{obs:ex-distinct}
In an $n$-representable query hypergraph with $n\ge1$, two
different query labels cannot specify the same triple of memory
positions.
\end{observation}
\begin{proof}
If queries $u\ne v$ had the same three positions, they would
have the same answer under every memory assignment.  But the
singleton set $\{u\}$ must be representable and requires the
answer to $u$ to be one and the answer to $v$ to be zero.
\end{proof}

Hence $\mathcal H$ has $m$ distinct query hyperedges. For a query
family $\mathcal X\subseteq E(\mathcal H)$, let
$d_{\mathcal X}(x)=|\{e\in\mathcal X:x\in e\}|$
be the incidence multiplicity of memory location $x$.
Two \emph{disjoint} query families $\mathcal L,\mathcal R$ form
a \emph{balanced trade} if
$d_{\mathcal L}(x)=d_{\mathcal R}(x)$ for every vertex $x$.
They have no common queries but may share memory locations.
Such a trade is forbidden by the exact-one counting rule:

\begin{lemma}[Balanced-trade obstruction]
\label{lem:trade}
Let $\mathcal H$ be an $n$-representable EXACTLY-ONE query
hypergraph. Suppose that $\mathcal L$ and $\mathcal R$ are
two disjoint, nonempty families of hyperedges of $\mathcal H$,
each containing exactly $t$ hyperedges, such that
\[
    d_{\mathcal L}(x)=d_{\mathcal R}(x)
    \qquad\text{for every }x\in V(\mathcal H).
\]
Then $2t-1>n$. In other words, an $n$-representable
EXACTLY-ONE query hypergraph cannot contain a balanced
trade consisting of $t$ hyperedges in each family whenever
$2t-1\le n$.
\end{lemma}

\begin{proof}
Suppose, for the sake of contradiction, that there exist
two disjoint families of hyperedges $\mathcal L$ and
$\mathcal R$ satisfying the conditions of the lemma, with
$2t-1\le n$.

Recall that each vertex of $\mathcal H$ corresponds to a
memory location and each hyperedge corresponds to an
element of the universe. For a given assignment $Y$ of
binary values to the memory locations, let $Y_x$ denote
the value stored at the memory location corresponding
to the vertex $x$.

For a hyperedge $e=\{x,y,z\}$, define
\[
    w_Y(e)=Y_x+Y_y+Y_z.
\]
Thus, $w_Y(e)$ denotes the number of memory locations
containing a one among the three locations probed by the
query corresponding to $e$. Recall that the EXACTLY-ONE
query function returns one if and only if exactly one
of the three probed memory locations contains a one.
Therefore, if $Y$ is a memory assignment representing
a set $S$, then
\[
    w_Y(e)=1
    \quad\text{if and only if}\quad
    e\in S.
\]
In particular, if $e\notin S$, then
$w_Y(e)\in\{0,2,3\}$. Throughout this proof, all additions
are performed over the integers.

\medskip
\noindent\textbf{Step 1. Counting the number of ones
probed by the two families of queries.}

Consider an arbitrary assignment $Y$ of binary values
to the memory locations. We first count the total number
of ones encountered while answering all the queries
corresponding to the hyperedges in $\mathcal L$.
Here, if a memory location is probed by more than one
query, its value is counted once for each such query.

We can perform this counting in two different ways.
First, we can consider each hyperedge $e\in\mathcal L$
and count the number of ones among its three memory
locations. Summing over all the hyperedges in
$\mathcal L$, we obtain
\[
    \sum_{e\in\mathcal L}w_Y(e)
    =\sum_{e\in\mathcal L}\sum_{x\in e}Y_x.
\]

Alternatively, we can consider each memory location
individually and determine how many times it is probed
by the queries in $\mathcal L$. Recall that
$d_{\mathcal L}(x)$ is the number of hyperedges in
$\mathcal L$ containing the vertex $x$.

If $Y_x=1$, then the memory location corresponding to
$x$ contributes exactly $d_{\mathcal L}(x)$ to the
above sum. On the other hand, if $Y_x=0$, then it
contributes nothing to the sum. Thus, the contribution
of the memory location corresponding to $x$ is
$d_{\mathcal L}(x)Y_x$. Summing over all the memory
locations, we obtain
\[
    \sum_{e\in\mathcal L}w_Y(e)
    =
    \sum_{x\in V(\mathcal H)}d_{\mathcal L}(x)Y_x.
\]
Similarly, for the family $\mathcal R$, we have
\[
    \sum_{e\in\mathcal R}w_Y(e)
    =
    \sum_{x\in V(\mathcal H)}d_{\mathcal R}(x)Y_x.
\]

By the hypothesis of the lemma, every memory location
is probed the same number of times by the queries in
$\mathcal L$ as by the queries in $\mathcal R$. That is,
\[
    d_{\mathcal L}(x)=d_{\mathcal R}(x)
    \qquad\text{for every }x\in V(\mathcal H).
\]
Consequently,
\begin{equation}
    \label{eq:ex-incidence-equality}
    \begin{aligned}
        \sum_{e\in\mathcal L}w_Y(e)
        &=\sum_{x\in V(\mathcal H)}
          d_{\mathcal L}(x)Y_x\\
        &=\sum_{x\in V(\mathcal H)}
          d_{\mathcal R}(x)Y_x\\
        &=\sum_{e\in\mathcal R}w_Y(e).
    \end{aligned}
\end{equation}

Thus, irrespective of how the memory locations are
assigned binary values, the total number of ones
encountered while answering the queries in
$\mathcal L$ must be equal to the total number of
ones encountered while answering the queries in
$\mathcal R$.

\medskip
\noindent\textbf{Step 2. Constructing a set that cannot
be represented.}

We now use the equality established in
\eqref{eq:ex-incidence-equality} to construct a set
of at most $n$ elements that cannot be represented
by the scheme.

Choose an arbitrary hyperedge $e_0\in\mathcal R$
and consider the set
\[
    S=\mathcal L\cup
    \bigl(\mathcal R\setminus\{e_0\}\bigr).
\]
Here, as before, we identify each hyperedge with its
corresponding element of the universe. In other words,
we wish to store all the elements corresponding to
the hyperedges in $\mathcal L$ and all but one of
the elements corresponding to the hyperedges in
$\mathcal R$.

Since $\mathcal L$ and $\mathcal R$ are disjoint
and each contains exactly $t$ hyperedges, we have
\[
    |S|=t+(t-1)=2t-1\le n.
\]
Since $\mathcal H$ is $n$-representable, there must
exist a memory assignment $Y$ that represents $S$.

Consider first the queries corresponding to the
hyperedges in $\mathcal L$. Since every hyperedge
of $\mathcal L$ belongs to $S$, the query corresponding
to each of these hyperedges must return one. By the
definition of the EXACTLY-ONE query function, exactly
one of the three memory locations associated with
each such hyperedge must contain a one. Therefore,
\[
    w_Y(e)=1
    \qquad\text{for every }e\in\mathcal L.
\]
Since there are exactly $t$ hyperedges in $\mathcal L$,
we obtain
\begin{equation}
    \label{eq:ex-left-sum}
    \sum_{e\in\mathcal L}w_Y(e)
    =\sum_{e\in\mathcal L}1
    =t.
\end{equation}

Next, consider the queries corresponding to the
hyperedges in $\mathcal R$. All the hyperedges of
$\mathcal R$, except $e_0$, belong to $S$. Hence,
\[
    w_Y(e)=1
    \qquad\text{for every }
    e\in\mathcal R\setminus\{e_0\}.
\]
Since there are exactly $t-1$ such hyperedges,
we obtain
\begin{equation}
    \label{eq:ex-right-sum}
    \begin{aligned}
        \sum_{e\in\mathcal R}w_Y(e)
        &=
        \sum_{e\in\mathcal R\setminus\{e_0\}}
        w_Y(e)+w_Y(e_0)\\
        &=(t-1)+w_Y(e_0).
    \end{aligned}
\end{equation}

However, by \eqref{eq:ex-incidence-equality}, the
two sums in \eqref{eq:ex-left-sum} and
\eqref{eq:ex-right-sum} must be equal. Consequently,
\[
    t=(t-1)+w_Y(e_0),
\]
which implies that
\[
    w_Y(e_0)=1.
\]

Thus, exactly one of the three memory locations
associated with the hyperedge $e_0$ contains a one.
By the definition of the EXACTLY-ONE query function,
the query corresponding to $e_0$ must therefore
return one.

This contradicts the fact that $e_0\notin S$, for
which the correctness of the scheme requires the
query to return zero.

Hence, the set $S$, despite containing at most $n$
elements, cannot be represented by the scheme. This
contradicts the assumption that $\mathcal H$ is
$n$-representable and completes the proof.
\end{proof}

The obstruction explains the structural goal of the proof:
find a trade with $|\mathcal L|=|\mathcal R|=2\ell$,
which is impossible when $n=4\ell-1$. Short auxiliary
cycles will first let us pass to a linear query hypergraph,
where synchronised rainbow cycles generate the trade.

\subsection{Short auxiliary cycles and the removal of repeated pairs}
\label{subsec:ex-linear}

Consider the pair of tables $A,B$.  Let $P_{AB}$ be the set of
distinct ordered pairs $(a,b)$ that occur as the first two
coordinates of a query triple.  Construct a bipartite auxiliary
graph $D_{AB,C}$ as follows.  Its left vertex class is $P_{AB}$,
its right vertex class is the set of the $s$ positions of $C$,
and each query $(a,b,c)$ supplies an edge from the left vertex
$(a,b)$ to the right vertex $C_c$.  Observation~\ref{obs:ex-distinct}
ensures that this auxiliary graph is simple.  It can nevertheless
have cycles, and a left vertex may have many neighbours.

A positive query using an $A,B$ pair ensures that its two bits are not both one. Under this condition, the EXACTLY-ONE answer agrees with the parity of the three bits. The precise local identity and its derivation appear below; it is what makes short cycles impossible.

\paragraph*{The local parity identity.}\label{app:local-parity}
We establish the local parity property used to rule out short
cycles in the auxiliary graph. Fix two memory locations
$A_a$ and $B_b$, and consider all queries whose first two
probe addresses are $(a,b)$. These queries access the same
two bits $Y_{A_a}$ and $Y_{B_b}$, but may access different
locations in the third table $C$.

Suppose that at least one query using the pair $(a,b)$ is
positive. Since the decoder returns one precisely when
exactly one of its three input bits is one, we must have
$(Y_{A_a},Y_{B_b})\neq(1,1)$. Indeed, if both bits were
one, every query using this pair would already contain
at least two ones and would necessarily return zero,
regardless of its third input.

Consequently, the pair $(Y_{A_a},Y_{B_b})$ must be one
of $(0,0)$, $(0,1)$, or $(1,0)$. We examine these
possibilities.

If $(Y_{A_a},Y_{B_b})=(0,0)$, the EXACTLY-ONE decoder
returns one precisely when the third bit is one.
Thus, for every third-table location $C_c$,
the query answer is $Y_{C_c}$.

If $(Y_{A_a},Y_{B_b})=(0,1)$ or $(1,0)$, the first
two bits already contain exactly one $1$. The query
therefore returns one precisely when the third bit
is zero. In this case, the answer is $1-Y_{C_c}$.

In both cases, the answer agrees with the parity of
the three probed bits. Hence, whenever at least one
query using $(a,b)$ is positive, we have
\begin{equation}\label{eq:ex-local-parity}
f_{\mathrm{EX1}}(Y;(a,b,c))
\equiv Y_{A_a}+Y_{B_b}+Y_{C_c}\pmod 2
\end{equation}
for every query using the same pair $(a,b)$.

Importantly, the identity holds not only for the
positive query but also for every negative query
sharing that pair. This follows because the
condition $(Y_{A_a},Y_{B_b})\neq(1,1)$ depends
only on the first two memory locations and is
independent of the third address.

Now consider two queries $(a,b,c)$ and $(a,b,c')$
sharing the same pair $(a,b)$. Under the above
condition, applying Equation~\eqref{eq:ex-local-parity}
to both queries and adding over $\mathbb F_2$ gives
\[
\begin{aligned}
&f_{\mathrm{EX1}}(Y;(a,b,c))
 +f_{\mathrm{EX1}}(Y;(a,b,c'))\\
&\qquad\equiv
2Y_{A_a}+2Y_{B_b}+Y_{C_c}+Y_{C_{c'}}\\
&\qquad\equiv Y_{C_c}+Y_{C_{c'}}\pmod 2.
\end{aligned}
\]
Thus, the contribution of the shared $A,B$-pair
cancels, leaving only the two third-table bits.

This cancellation is the key to the short-cycle
argument. If every left vertex of an auxiliary
cycle is incident with at least one positive
query on the cycle, the local parity identity
applies to all its edges. Summing their answers
over $\mathbb F_2$ then gives zero, because
every memory location occurring on the cycle
contributes an even number of times. However, correctness allows
us to prescribe an odd number of positive
queries on the cycle while keeping at least one
positive query at each left vertex. Their answers
would have odd parity, contradicting the
identity. This is why such short cycles cannot
occur in a correct EXACTLY-ONE scheme.

\begin{lemma}[Short auxiliary cycles are forbidden]
\label{lem:auxcycles}
Let $\mathcal H$ be $n$-representable.  If $j\ge2$ and
$j+1\le n$, then $D_{AB,C}$ has no cycle of length $2j$.
\end{lemma}
\begin{proof}[Proof of Lemma~\ref{lem:auxcycles}]
Suppose, for a contradiction, that the auxiliary bipartite
graph $D_{AB,C}$ contains a cycle of length $2j$, where
$j\ge 2$ and $j+1\le n$. Write this cycle as
\[
p_1,C_{c_1},p_2,C_{c_2},\ldots,
p_j,C_{c_j},p_1,
\]
where $p_1,\ldots,p_j$ are distinct vertices of
$P_{AB}$ and $C_{c_1},\ldots,C_{c_j}$ are distinct
third-table locations. Throughout the proof, indices
are interpreted modulo $j$, so that $p_{j+1}=p_1$
and $c_0=c_j$, and likewise $v_0=v_j$ below.

Recall that a left vertex $p_i=(a_i,b_i)$ represents
a pair of first-two-probe addresses. Each edge of
the auxiliary graph corresponds to a query element
whose first two probe addresses are given by its
left endpoint and whose third address is given by
its right endpoint.

For each $i\in[j]$, let $u_i$ be the query element
corresponding to the edge $p_iC_{c_i}$, and let
$v_i$ be the query element corresponding to the
edge $C_{c_i}p_{i+1}$. Thus, the two cycle queries
incident with $p_i$ are $u_i$ and $v_{i-1}$.
Since the cycle consists of $2j$ distinct edges,
the query elements
\[
u_1,v_1,u_2,v_2,\ldots,u_j,v_j
\]
are pairwise distinct.

We first construct a stored set that will lead to
a contradiction. Consider the following two cases.

If $j$ is odd, choose
\[
S=\{u_1,u_2,\ldots,u_j\}.
\]
Then $|S|=j\le n$. Moreover, exactly one of the
two cycle queries incident with each left vertex
$p_i$ belongs to $S$, namely $u_i$.

If $j$ is even, choose
\[
S=\{u_1,u_2,\ldots,u_j\}\cup\{v_1\}.
\]
In this case, $|S|=j+1\le n$. Every left vertex
$p_i$ still has at least one incident query
belonging to $S$, because $u_i\in S$ for all
$i\in[j]$. The additional query $v_1$ merely
changes the number of selected cycle queries
from even to odd.

Consequently, in both cases, the chosen set $S$
has the following properties:
\begin{enumerate}
\item $|S|\le n$, so the scheme must represent $S$;
\item every left vertex $p_i$ has at least one
      incident cycle query belonging to $S$;
\item the number of cycle queries belonging to
      $S$ is odd.
\end{enumerate}

Let $Y$ denote the memory assignment representing
this set $S$. By correctness, a query corresponding
to a cycle edge returns one if and only if its
label belongs to $S$.

We now examine the consequences of the second
property. Fix an arbitrary left vertex
$p_i=(a_i,b_i)$. Since $u_i\in S$, correctness
requires
\[
f_{\mathrm{EX1}}(Y;(a_i,b_i,c_i))=1.
\]
The EXACTLY-ONE decoder returns one precisely
when exactly one of its three input bits is one.
Therefore, the first two bits
$Y_{A_{a_i}}$ and $Y_{B_{b_i}}$ cannot both be one.
Indeed, if both were one, the query $u_i$ would
contain at least two ones and would necessarily
return zero, regardless of its third bit.

Thus,
\[
(Y_{A_{a_i}},Y_{B_{b_i}})\neq(1,1).
\]
By the local parity identity
\eqref{eq:ex-local-parity}, whenever this
condition holds, the EXACTLY-ONE answer agrees
with the parity of the three probed bits.
Importantly, this identity applies to every
query using the pair $p_i$, not only to the
positive query $u_i$.

In particular, applying the identity to the
two cycle queries $u_i$ and $v_{i-1}$ gives
\[
\begin{aligned}
f_{\mathrm{EX1}}(Y;u_i)
&\equiv
Y_{A_{a_i}}+Y_{B_{b_i}}+Y_{C_{c_i}}
\pmod 2,\\
f_{\mathrm{EX1}}(Y;v_{i-1})
&\equiv
Y_{A_{a_i}}+Y_{B_{b_i}}+Y_{C_{c_{i-1}}}
\pmod 2.
\end{aligned}
\]
Here, $f_{\mathrm{EX1}}(Y;u)$ denotes the answer
obtained by applying the decoder to the three
memory locations associated with query $u$.

Adding these two identities over $\mathbb F_2$,
the contributions of the common first-two-probe
pair cancel. Hence,
\[
\begin{aligned}
&f_{\mathrm{EX1}}(Y;u_i)
 +f_{\mathrm{EX1}}(Y;v_{i-1})\\
&\qquad\equiv
Y_{C_{c_i}}+Y_{C_{c_{i-1}}}
\pmod 2.
\end{aligned}
\]

We now sum this identity over all $i\in[j]$.
The left-hand side contains the answers of all
$2j$ cycle queries, each appearing exactly once.
Therefore,
\[
\begin{aligned}
&\sum_{i=1}^{j}
\bigl(
f_{\mathrm{EX1}}(Y;u_i)
+f_{\mathrm{EX1}}(Y;v_{i-1})
\bigr)\\
&\qquad\equiv
\sum_{i=1}^{j}
\bigl(
Y_{C_{c_i}}+Y_{C_{c_{i-1}}}
\bigr)
\pmod 2.
\end{aligned}
\]

Since the indices are cyclic, every third-table
bit $Y_{C_{c_i}}$ appears exactly twice on the
right-hand side: once with index $i$ and once
with index $i+1$. These two occurrences cancel
modulo two. Consequently,
\[
\sum_{i=1}^{j}
\bigl(
f_{\mathrm{EX1}}(Y;u_i)
+f_{\mathrm{EX1}}(Y;v_i)
\bigr)
\equiv 0\pmod 2.
\]

Thus, the number of positive answers among the
queries corresponding to the cycle edges must
be even.

On the other hand, recall how the stored set
$S$ was chosen. If $j$ is odd, exactly $j$
cycle queries belong to $S$. If $j$ is even,
exactly $j+1$ cycle queries belong to $S$.
In either case, this number is odd.

By correctness, precisely these selected queries
must return one, while all remaining cycle
queries must return zero. Therefore,
\[
\sum_{i=1}^{j}
\bigl(
f_{\mathrm{EX1}}(Y;u_i)
+f_{\mathrm{EX1}}(Y;v_i)
\bigr)
\equiv 1\pmod 2.
\]

This contradicts the preceding identity, which
requires the same sum to be zero. Hence the
auxiliary graph $D_{AB,C}$ cannot contain a cycle
of length $2j$ whenever $j\ge2$ and $j+1\le n$.
\end{proof}

When $n=4\ell-1$ and $\ell\ge2$, the inequality
$j+1\le 4\ell-1$ holds for every $2\le j\le2\ell$.
Thus $D_{AB,C}$ contains no cycles of lengths
$4,6,\ldots,4\ell$.  The absence of these short cycles
makes it possible to remove the queries with repeated
$A,B$ pairs at a comparatively small cost.  We first
record the elementary extremal estimate used to measure
that cost.

The standard high-girth estimate of Alon, Hoory, and Linial~\cite{AHL02} implies that a simple graph with at most $s$ vertices and no cycle of length at most $2\ell$ has $O_\ell(s^{1+1/\ell})$ edges. We include its elementary proof below.

\paragraph*{Elementary high-girth bound of Alon--Hoory--Linial.}\label{app-proof-lem-moore}
The following standard consequence of the Moore bound~\cite{AHL02} is included with proof for completeness.
\begin{lemma}[High girth forces few edges]\label{lem:moore}
For every fixed $\ell\ge2$, a simple graph $J$ on at most
$s$ vertices containing no cycle of length at most $2\ell$
has $O_\ell(s^{1+1/\ell})$ edges.
\end{lemma}

\begin{proof}[Proof of Lemma~\ref{lem:moore}]
Let $v=|V(J)|\le s$ and $e=|E(J)|$.  If $e\le2v$,
the assertion is immediate.  Otherwise the average degree
$d=2e/v$ exceeds four.  Repeatedly delete vertices whose
current degree is strictly less than $d/2$, along with
all incident edges.  Fewer than $v(d/2)=e$ edges can be
deleted, so a nonempty subgraph $J'$ remains with minimum
degree $\delta\ge d/2>2$.

Choose a vertex $x$ of $J'$.  Since $J'$ has no cycle of
length at most $2\ell$, the paths obtained by exploring
from $x$ to distance $\ell$ do not merge.  Hence the
successive distance levels contain at least
$1,\delta,\delta(\delta-1),\ldots,
\delta(\delta-1)^{\ell-1}$ vertices.  In particular,
\[
 s\ge v\ge |V(J')|\ge(\delta-1)^\ell.
\]
It follows that $\delta\le1+s^{1/\ell}$, and therefore
$d\le2+2s^{1/\ell}$.  Since $e=vd/2$ and $v\le s$,
we obtain $e=O_\ell(s^{1+1/\ell})$.
\end{proof}

A three-partite hypergraph is called \emph{linear} when
any two different hyperedges share at most one memory
vertex.  We now show that by deleting relatively few
queries we can enforce this property.  This step is
necessary because only for a linear hypergraph will its
$A,B$ projection be a simple graph properly coloured by
the third coordinates.

\begin{lemma}[Removing repeated probe pairs]\label{lem:delete}
If $\mathcal H$ is $(4\ell-1)$-representable, then at most
$O_\ell(s^{3/2+1/(2\ell)})$ hyperedges can be deleted
so that the remaining three-partite hypergraph
$\mathcal H_0$ is linear.
\end{lemma}
\begin{proof}[Proof of Lemma~\ref{lem:delete}]
We first handle pairs of positions of type $A,B$.
In $D=D_{AB,C}$, let $d_D(p)$ denote the degree of a
left vertex $p\in P_{AB}$.  Let
\[
 R_{AB}=\{p\in P_{AB}:d_D(p)\ge2\},\qquad r=|R_{AB}|.
\]
Thus $R_{AB}$ consists exactly of the first-two-probe pairs
used by at least two different queries.  We will bound
the total number of queries incident with such pairs.

For each $p\in R_{AB}$ choose two different neighbours
$C_{c_p}$ and $C_{c'_p}$ in $D$.  Construct a graph $J$
whose vertices are the $s$ locations of $C$ and whose
edge associated with $p$ joins $C_{c_p}$ to $C_{c'_p}$.
Two different vertices $p,p'$ cannot produce the same
edge in $J$, because their two common neighbours would
give a $4$-cycle in $D$, forbidden by
Lemma~\ref{lem:auxcycles}.  Thus $J$ is simple and
has exactly $r$ edges.

More generally, if $J$ had a cycle of length $j$ with
$3\le j\le2\ell$, replacing each edge of that cycle
by its two-edge path through the corresponding vertex
$p\in R_{AB}$ would give a cycle of length $2j$ in $D$.
All these intermediate vertices are distinct because the
edges of $J$ came from different $p$'s.  This again
contradicts Lemma~\ref{lem:auxcycles}.  Consequently,
$J$ has no cycle of length at most $2\ell$, and
Lemma~\ref{lem:moore} gives
\begin{equation}\label{eq:ex-r-bound}
 r=|E(J)|=O_\ell(s^{1+1/\ell}).
\end{equation}

We must still control the degrees of these $r$ repeated
pairs; bounding their number alone is not enough.
Since $D$ contains no $4$-cycle, any two distinct
$C$-positions have at most one common neighbour in
$P_{AB}$.  Counting pairs of neighbours at each left
vertex gives
\begin{equation}\label{eq:comb2}
 \sum_{p\in P_{AB}}\binom{d_D(p)}{2}
 \le\binom{s}{2}.
\end{equation}
For every integer $d\ge2$, $(d-1)^2\le d(d-1)
=2\binom d2$.  Using the Cauchy--Schwarz inequality,
\begin{align*}
 \sum_{p\in R_{AB}}d_D(p)
 &=r+\sum_{p\in R_{AB}}(d_D(p)-1)\\
 &\le r+\sqrt{r\sum_{p\in R_{AB}}(d_D(p)-1)^2}\\
 &\le r+\sqrt{2r\sum_{p\in P_{AB}}\binom{d_D(p)}2}\\
 &\le r+s\sqrt r\\
 &=O_\ell(s^{3/2+1/(2\ell)}),
\end{align*}
where the last step uses \eqref{eq:ex-r-bound}.
The sum on the left counts every query whose $A,B$ pair
occurs more than once.  Delete all such queries.

The EXACTLY-ONE decoder is symmetric in its three
inputs, so the same argument applies to repeated
$A,C$ pairs and repeated $B,C$ pairs, after permuting
the table roles.  Deleting all queries containing any
pair that occurs in at least two original hyperedges
therefore removes at most three times the displayed
bound.  In the remaining hypergraph $\mathcal H_0$,
no pair of memory positions is contained in two
different edges; equivalently, $\mathcal H_0$ is linear.
\end{proof}

This lemma says that a $(4\ell-1)$-representable hypergraph can
be reduced to a linear one while losing only
$O_\ell(s^{3/2+1/(2\ell)})$ queries.  Since this is
smaller than our target bound $s^{3/2+1/\ell}$,
it suffices to control the number of edges of
$\mathcal H_0$.  Linearity now permits us to move
from hypergraphs to properly coloured ordinary graphs.

\begin{observation}[Projection of a linear query hypergraph]
\label{obs:ex-projection}
For a linear three-partite hypergraph
$\mathcal H_0\subseteq A\times B\times C$, construct
a bipartite graph $G$ on the memory positions $A\cup B$
by replacing each hyperedge $(a,b,c)$ by the edge $ab$
of colour $c$.  Then $G$ is simple, its edge colouring
is proper, it has at most $s$ colours and at most
$2s$ vertices, and
$|E(G)|=|E(\mathcal H_0)|$.
\end{observation}
\begin{proof}
Two hyperedges cannot have the same $(a,b)$ pair,
so their projections are distinct edges and $G$ is
simple.  If two projected edges incident with $a\in A$
had the same colour $c$, the corresponding hyperedges
would share the two positions $a$ and $c$, contrary
to linearity; the argument at $b\in B$ is identical.
Thus the colouring is proper, meaning adjacent edges
have different colours.  The remaining assertions
follow from the sizes of the three memory tables.
\end{proof}

We now have a properly edge-coloured bipartite graph.
The remaining challenge is to find \emph{two} cycles,
not just one: they must have matching colours in
corresponding cyclic positions, so that alternating
their query edges will give a balanced trade.

\subsection{Finding two synchronised rainbow cycles}
\label{subsec:ex-sync}

An edge-coloured graph is called \emph{rainbow} on a
collection of edges if no colour occurs twice in that
collection.  In particular, a rainbow cycle has
distinct edge colours.  We need two vertex-disjoint
rainbow cycles whose edge colours occur in the same
cyclic order.  Their vertices must also alternate
between $A$ and $B$ in the same positions.  The next
lemma finds precisely this structure by passing to a
graph of ordered pairs.

Our sole non-elementary input is the following published extremal result.

Janzer's Theorem~3.1~\cite{Janzer23} gives the bounded-conflict even-cycle result: a sufficiently dense graph contains a $2\ell$-cycle avoiding locally bounded vertex and edge conflicts. We state its hypotheses explicitly as Lemma~\ref{lem:conflict} below.

\paragraph*{The bounded-conflict cycle theorem.}\label{app:conflict-theorem}
The following statement is Theorem~3.1 of~\cite{Janzer23}, numbered as in
the arXiv version of that paper (arXiv:2006.01062, version~3). Only names differ:
Janzer's graph $G$, its number of vertices $n$, and his parameters $k$, $s$
and $C$ are our $Q$, $N$, $\ell$, $h$ and $K$, and the vertices carry other
letters; the hypotheses and the conclusion are otherwise his. The theorem is
stated for every host graph, not only for almost-regular ones: the reduction
to a subgraph whose maximum and minimum degrees differ by at most a constant
factor, by a lemma of Jiang and Seiver~\cite[Lemma~3.3]{Janzer23}, is part of
Janzer's proof, so no such reduction is needed when we apply it. It is the
only non-elementary input to the synchronised-cycle construction.
\begin{lemma}[Bounded-conflict even cycle; Janzer, Theorem~3.1]
\label{lem:conflict}
Fix integers $\ell\ge2$ and $h\ge1$.  There exists a
constant $K=K(\ell,h)$ such that the following holds.
Let $Q$ be a graph with $N$ vertices and at least
$KN^{1+1/\ell}$ edges.  Let $\sim$ be a symmetric
relation on $V(Q)$, and let $\approx$ be a relation
on $E(Q)$.  Suppose that
\begin{enumerate}
\item for every $u,v\in V(Q)$, at most $h$ neighbours
      $w$ of $v$ satisfy $u\sim w$;
\item for every edge $e\in E(Q)$ and vertex $v\in V(Q)$,
      at most $h$ edges $vw$ incident with $v$ satisfy
      $e\approx vw$.
\end{enumerate}
Then $Q$ contains a cycle of length $2\ell$ such that
no two distinct vertices on the cycle are related by
$\sim$ and no two distinct edges on the cycle are
related by $\approx$.
\end{lemma}

We now verify that the hypotheses of this theorem can
be met in the product graph naturally associated with
$G$.  The construction is given in full because its
choice of vertex classes is what guarantees the
parity alignment needed for our trade.

\begin{lemma}[Synchronised, parity-aligned rainbow cycles]
\label{lem:sync}
For every fixed integer $\ell\ge2$, there is a constant
$K_\ell>0$ with the following property.  Let $G$ be a
properly edge-coloured bipartite graph with vertex
classes $A,B$, each containing at most $s$ vertices,
and with at most $s$ colours.  If
$|E(G)|>K_\ell s^{3/2+1/\ell},$
then $G$ contains two vertex-disjoint rainbow cycles
$C_1=(e^1_1,\ldots,e^1_{2\ell}),\qquad C_2=(e^2_1,\ldots,e^2_{2\ell})$
with the following properties:
\begin{enumerate}
\item the edges are listed in their cyclic traversal
      orders, and the two traversals meet the classes
      $A$ and $B$ in the same alternating order;
\item their colours agree at every cyclic position,
      that is,
      $\operatorname{col}(e_i^1)=\operatorname{col}(e_i^2)$
      for every $1\le i\le2\ell$.
\end{enumerate}
\end{lemma}
\begin{proof}[Proof of Lemma~\ref{lem:sync}]
Let $M=|E(G)|$, and list the colours as
$1,\ldots,s$, allowing unused colours.  For each
colour $c$, let $d_c$ be the number of edges of colour
$c$.  Because the colouring is proper, every colour
class is a matching.  In particular, two distinct
edges of the same colour have distinct $A$ endpoints
and distinct $B$ endpoints.

Construct the \emph{ordered-pair product graph} $Q$.
Its left vertices are ordered pairs $(a_1,a_2)$ of
distinct vertices of $A$, and its right vertices
are ordered pairs $(b_1,b_2)$ of distinct vertices
of $B$.  Join $(a_1,a_2)$ to $(b_1,b_2)$ when
$a_1b_1$ and $a_2b_2$ are edges of $G$ having the
same colour, and assign that common colour to the
product edge.  The product graph is bipartite and
has at most
\begin{equation}\label{eq:ex-product-vertices}
 N:=|V(Q)|\le 2s(s-1)\le2s^2
\end{equation}
vertices.

For every colour $c$, any ordered pair of different
edges of colour $c$ produces one product edge, and
different ordered pairs produce different product
edges.  Consequently,
\begin{equation}\label{eq:ex-product-edges}
 |E(Q)|=\sum_{c=1}^s d_c(d_c-1)
 =\sum_{c=1}^s d_c^2-M
 \ge \frac{M^2}{s}-M,
\end{equation}
where the final inequality is Cauchy--Schwarz and
$\sum_c d_c=M$.

The graph $Q$ was designed so that a cycle in it
projects to two walks in $G$ that use the same
edge colours in the same order.  We must ensure
that these walks are simple cycles, do not share
vertices, and are rainbow.  We achieve this by
specifying two bounded conflict relations.

For product vertices $x=(x_1,x_2)$ and
$y=(y_1,y_2)$, declare $x\sim y$ if they have
an original vertex in common, that is, if
$x_i=y_j$ for some $i,j\in\{1,2\}$.  (The two
coordinates of each individual product vertex
are already distinct.)  For two product edges,
declare them related by $\approx$ when their
colours are equal.

We check the first bounded-conflict condition.
Fix product vertices $x$ and $y$.  If a neighbour
$z=(z_1,z_2)$ of $y$ conflicts with $x$,
then $z_i=x_j$ for at least one of the four
choices of $(i,j)\in\{1,2\}^2$.  With this
equality fixed, the original edge $y_iz_i$
is specified and so is its colour.  Since the
colouring of $G$ is proper, there is at most
one possible neighbour of $y_{3-i}$ connected
by that same colour, determining the other
coordinate of $z$.  Thus each of the four
choices yields at most one neighbour $z$,
and at most four neighbours of $y$ conflict
with $x$.

For the second condition, fix a product edge
of colour $c$ and a product vertex $y$.
There is at most one product edge of colour
$c$ incident with $y$: the edges of colour
$c$ in $G$ form a matching, so each coordinate
of $y$ has at most one neighbour by a colour-$c$
edge.  Thus the edge-conflict bound is one.
Both assumptions of Lemma~\ref{lem:conflict}
therefore hold with $h=4$.

By \eqref{eq:ex-product-vertices} and
\eqref{eq:ex-product-edges}, choosing $K_\ell$
sufficiently large ensures that
$|E(Q)|\ge K(\ell,4)N^{1+1/\ell}$.
To see this explicitly, the hypothesis
$M>K_\ell s^{3/2+1/\ell}$ implies $M\ge 2s$ for $K_\ell\ge2$.
Thus $M^2/s-M\ge M^2/(2s)$, so for large enough $K_\ell$,
\[
 |E(Q)|\ge \frac{M^2}{2s}
 >\frac{K_\ell^2}{2}s^{2+2/\ell}
 \ge K(\ell,4)(2s^2)^{1+1/\ell}
 \ge K(\ell,4)N^{1+1/\ell}.
\]
Here $K_\ell$ absorbs all constants depending
only on $\ell$.

Lemma~\ref{lem:conflict} supplies a $2\ell$-cycle
in $Q$ whose distinct product vertices do not
conflict and whose distinct product edges have
different colours.  Project each product vertex
onto its first coordinate to obtain a closed
walk in $G$, and do the same for the second
coordinates.  Since no two distinct product
vertices share any original coordinate, each
projected walk visits $2\ell$ distinct vertices,
so both are simple $2\ell$-cycles.  The same
nonconflict property shows that the two cycles
have no vertex in common.

Each product edge is formed by two original
edges of the same colour.  The projected
cycles therefore have the same sequence of
colours, and the edge-conflict condition makes
that sequence rainbow.  Finally, the left
vertices of $Q$ are ordered pairs from $A$
and the right vertices are ordered pairs from
$B$.  Consequently, both projections visit
$A$ and $B$ in the same alternating order.
This gives the required parity alignment.
\end{proof}

The last lemma provides more than two cycles
with the same set of colours: the colour at
each position agrees, and the two cycles have
the same $A,B$ parity.  These are precisely
the properties needed to balance the incidence
counts when we alternate their edges.

\subsection{The balanced trade and the storage bound}
\label{subsec:ex-trade}

We now return to the obstruction from
Lemma~\ref{lem:trade}.  The following observation
shows why the cycle configuration found above
produces such an obstruction.

\begin{lemma}[Synchronised cycles form a balanced trade]
\label{lem:ex-cycle-trade}
Let a linear three-partite query hypergraph
$\mathcal H_0$ have $A,B$ projection $G$,
whose edges are coloured by their $C$-coordinates.
Suppose $G$ contains the two cycles
$C_1=(e^1_1,\ldots,e^1_{2\ell})$ and
$C_2=(e^2_1,\ldots,e^2_{2\ell})$ given by
Lemma~\ref{lem:sync}.  Define query families
$\mathcal L=\{e_i^1:i\text{ odd}\}\cup\{e_i^2:i\text{ even}\}$
and $\mathcal R=\{e_i^1:i\text{ even}\}\cup\{e_i^2:i\text{ odd}\}$.
Here each projected edge is identified with its
unique query hyperedge in $\mathcal H_0$.
Then $\mathcal L$ and $\mathcal R$ are disjoint,
each has $2\ell$ queries, and
$d_{\mathcal L}(x)=d_{\mathcal R}(x)$ for
every memory vertex $x\in A\cup B\cup C$.
\end{lemma}
\begin{proof}[Proof of Lemma~\ref{lem:ex-cycle-trade}]
The cycles are vertex-disjoint, and each has
$2\ell$ distinct edges.  Therefore their
$4\ell$ query labels are all different.
The alternating definition places exactly
$\ell$ edges of each cycle in $\mathcal L$
and the other $\ell$ in $\mathcal R$.
Hence the two families are disjoint and
have $2\ell$ edges apiece.

Consider any vertex in $A\cup B$ lying on
one of the cycles.  It has exactly two
incident cycle edges, one at an odd position
and one at an even position.  Thus one of its
incident queries belongs to $\mathcal L$ and
the other belongs to $\mathcal R$.  Vertices
outside the two cycles belong to neither
family.  This proves equality of incidence
multiplicities at every $A$- and $B$-position.

Now consider a third-table position $c\in C$,
which is the colour $c$ in $G$.  For every
index $i$, the two projected edges $e_i^1$
and $e_i^2$ have the same colour.  Exactly
one of these two queries belongs to
$\mathcal L$, and the other belongs to
$\mathcal R$.  Thus the two families have
equal incidence counts at the position $c$.
This remains true whether or not a colour
occurs at more than one index; the rainbow
property in fact guarantees the colours at
different indices are distinct.

Every memory position therefore appears
equally often in the two families, so they
form a balanced trade.
\end{proof}

Combining Lemmas~\ref{lem:sync},
\ref{lem:ex-cycle-trade} and~\ref{lem:trade}
now gives the desired density bound.  It is
worth stressing the division of labour:
short auxiliary cycles control the loss in
linearisation; the product graph forces
synchronised cycles in the remaining dense
projection; and the balanced-trade lemma
uses the EXACTLY-ONE rule to contradict
correctness.  We can now prove the theorem.

\begin{proof}[Proof of Theorem~\ref{thm:exact}]
Let $\mathcal H$ be the three-partite query
hypergraph of a correct scheme supporting
all stored sets of size at most $4\ell-1$.
It has $m$ distinct hyperedges and three
vertex classes, each of size at most $s$.
By Lemma~\ref{lem:delete}, removing at most
$O_\ell(s^{3/2+1/(2\ell)})$ hyperedges
gives a linear subhypergraph $\mathcal H_0$.

Project $\mathcal H_0$ onto its $A,B$
coordinates and colour each resulting edge
by the corresponding $C$-coordinate.
By Observation~\ref{obs:ex-projection}, the
result is a properly edge-coloured bipartite
graph $G$ with at most $s$ vertices in each
part, at most $s$ colours, and
$|E(G)|=|E(\mathcal H_0)|$.

Suppose, for a contradiction, that
$|E(G)|>K_\ell s^{3/2+1/\ell}$,
where $K_\ell$ is the constant in
Lemma~\ref{lem:sync}.  That lemma gives
two vertex-disjoint, parity-aligned rainbow
$2\ell$-cycles with matching colours at
each position.  By Lemma~\ref{lem:ex-cycle-trade},
their edges produce a balanced trade
$\mathcal L,\mathcal R$ with
$|\mathcal L|=|\mathcal R|=2\ell$.
But $2(2\ell)-1=4\ell-1$, so
Lemma~\ref{lem:trade} rules out this trade
in a $(4\ell-1)$-representable hypergraph.
This contradiction proves
$|E(\mathcal H_0)|\le K_\ell s^{3/2+1/\ell}$.

Adding back the hyperedges removed during
linearisation yields
$m\le K_\ell s^{3/2+1/\ell}
+O_\ell(s^{3/2+1/(2\ell)})=O_\ell(s^{3/2+1/\ell})$,
which proves the asserted upper bound on $m$.
Since
$3/2+1/\ell=(3\ell+2)/(2\ell)$,
rearranging gives
$s=\Omega_\ell(m^{2\ell/(3\ell+2)})$.
\end{proof}

\begin{corollary}[Concrete thresholds]\label{cor:thresholds}
For the EXACTLY-ONE decoder,
$\sn^{f_{\mathrm{EX1}}}(m,15,3)=\Omega(m^{4/7}), \qquad \sn^{f_{\mathrm{EX1}}}(m,23,3)=\Omega(m^{3/5}).$
Moreover, for every $\varepsilon>0$, there is a
constant integer $n_\varepsilon$ such that
$\sn^{f_{\mathrm{EX1}}}(m,n_\varepsilon,3) =\Omega_\varepsilon(m^{2/3-\varepsilon}).$
\end{corollary}
\begin{proof}
The first two assertions follow from
Theorem~\ref{thm:exact} with $\ell=4$ and
$\ell=6$, since
$2\ell/(3\ell+2)$ then equals $4/7$ and
$3/5$, respectively.  For the final assertion,
observe that
$\frac23-\frac{2\ell}{3\ell+2} =\frac{4}{3(3\ell+2)}\longrightarrow0 \qquad (\ell\longrightarrow\infty).$
Choose a fixed integer $\ell\ge2$ so that
the last quantity is less than $\varepsilon$,
and put $n_\varepsilon=4\ell-1$.
\end{proof}

\begin{remark}[Colour-isomorphic cycles in the literature]\label{rem:ct}
Conlon and Tyomkyn~\cite{CT21} studied the least number $f_r(n,H)$ of colours
in a proper edge colouring of the complete graph $K_n$ that has no $r$
vertex-disjoint colour-isomorphic copies of a graph $H$. They proved
$f_2(n,C_6)=\Omega(n^{4/3})$~\cite[Theorem~4.4]{CT21}, using a bipartite graph
whose vertices are pairs of vertices on the two sides of a balanced partition,
joined when they span two edges of the same colour.
Janzer~\cite[Theorem~1.11]{Janzer23} proved
$f_r(n,C_{2k})=\Omega\bigl(n^{\frac{r}{r-1}\cdot\frac{k-1}{k}}\bigr)$, answering a
question of Conlon and Tyomkyn and proving a conjecture of Ge, Jing, Xu and
Zhang~\cite{GJXZ20}, by applying his Theorem~3.1 (our Lemma~\ref{lem:conflict})
to a graph of $r$-tuples. Lemma~\ref{lem:sync} is this argument for $r=2$, on a
host graph that is bipartite and far from complete. The published results
concern colourings of $K_n$ and do not apply to our graph $G$ directly.
Conversely, when the host graph is $K_n$ properly coloured with $c$ colours,
the edge count of the pair graph, as in the proof of Lemma~\ref{lem:sync},
exceeds the threshold of Lemma~\ref{lem:conflict} as soon as
$c\le\varepsilon n^{2-2/k}$ for a suitable $\varepsilon>0$, which is Janzer's bound
for $r=2$. So we know of no published result that gives Lemma~\ref{lem:sync}
directly or with a better exponent.
\end{remark}

\begin{remark}[What the trade needs]\label{rem:walks}
Lemma~\ref{lem:ex-cycle-trade} uses less than Lemma~\ref{lem:sync} provides.
Neither the rainbow property nor vertex-disjointness is needed: the
alternating construction works for any two closed walks
$(e^1_1,\ldots,e^1_{2\ell})$ and $(e^2_1,\ldots,e^2_{2\ell})$ in $G$ with
$\operatorname{col}(e^1_i)=\operatorname{col}(e^2_i)$ for every $i$. Indeed, each visit of a
walk to a vertex of $A\cup B$ uses one edge in an odd position and one in an
even position, so $d_{\mathcal L}(x)=d_{\mathcal R}(x)$ for every $x\in A\cup B$,
counted with multiplicity, and the colour condition gives the same at every
position of $C$. Edge-disjointness is not needed either, as long as no query
lies in both $\mathcal L$ and $\mathcal R$: Lemma~\ref{lem:trade} and its proof
hold for multisets, with $2t-1$ replaced by the number of distinct queries in
$\mathcal L$ plus the number in $\mathcal R$, minus one. We have not been able to
turn this into a better exponent. Relaxing the requirements relaxes the
conflict relations in Lemma~\ref{lem:conflict}, but only the constant
$K(\ell,h)$ in the edge threshold can change with the local conflict bound $h$, not the exponent $1+1/\ell$. Short cycles in the product graph $Q$
also remain necessary, at least for walks that visit $A$ at the same
positions. Two such walks never occupy the same vertex at the same position,
since by properness their next edges would then coincide and lie in both
$\mathcal L$ and $\mathcal R$; so the pairs of their vertices form a closed walk of
length $2\ell$ in $Q$. If $Q$ had no cycle of length at most $2\ell$, the edges
of that walk would form a forest, which the walk crosses equally often in each
direction, and then every edge of the first walk would lie in both $\mathcal L$
and $\mathcal R$.
\end{remark}

\begin{remark}[Use of external results and attribution]
\label{rem:ex-attribution}
The only non-elementary input in this section is
Janzer's bounded-conflict cycle theorem, specifically
Theorem~3.1 of~\cite{Janzer23}.
The short-cycle parity argument, deletion estimate,
ordered-pair construction, and balanced-trade
contradiction are given here with their proofs.
The synchronised-cycle lemma is a deduction from
the cited conflict theorem, not a verbatim
statement of that theorem.
\end{remark}

\section{The other twenty decoder classes: published lower bounds}
\label{sec:prior}
The two previous sections treat precisely the classes left
exceptional by Garg and Radhakrishnan~\cite{GR17,GRfull}.
Their published classification groups the remaining twenty classes
into seven two-probe decision-tree types, the majority function,
ten density-and-short-cycle types, and two linear-algebraic types.
The main theorem of~\cite{GRfull}, Theorem~4(a), states these bounds only in
the form $\Omega(m^{1-1/(cn)})$ for an unspecified constant $c>0$.
Table~\ref{tab:otherclasses} therefore gives, for each class, the exact
statement in~\cite{GRfull} (or elsewhere) behind its bound and the resulting
exponent at $n=15$ and $n=23$. We use these results as inputs rather than reproduce
their case-by-case proofs. Here $s_A(m,n,2)$ denotes the minimum storage in bits for the same membership problem with at most two adaptive probes.

\begin{table}[t]
\centering
\small
\renewcommand{\arraystretch}{1.15}
\begin{tabularx}{\textwidth}{@{}r>{\raggedright\arraybackslash}p{3.45cm}>{\raggedright\arraybackslash}Xcc@{}}
\toprule
\# & Representative $f$ & Lower bound on $s_N^f(m,n,3)$ and its source & $n=15$ & $n=23$\\
\midrule
\multicolumn{5}{@{}l}{\emph{Decision trees of depth at most two~\cite[\S4.1]{GRfull}}}\\
1 & $0$ & no scheme for $n\ge1$ & -- & --\\
2 & $1$ & no scheme & -- & --\\
3--7 & $x$; $x\wedge y$; $\bar x\vee\bar y$; $(x\wedge y)\vee(\bar x\wedge\bar y)$; $(x\wedge y)\vee(\bar x\wedge z)$ & at least $s_A(m,n,2)$~\cite[\S4.1]{GRfull}, and $s_A(m,n,2)$ is $\Omega(m^{2/3})$ for $n\ge3$~\cite[Thm.~19]{Kesh18}, $\Omega(m^{3/4})$ for $n\ge5$~\cite{BK20}, and $\Omega(m^{1-1/\lfloor n/4\rfloor})$ for $n\ge4$~\cite[Thm.~1.4(b)]{GR15} & $3/4$ & $4/5$\\
\addlinespace
\multicolumn{5}{@{}l}{\emph{Majority and density arguments~\cite[\S\S4.2--4.3]{GRfull}}}\\
8 & $x\wedge y\wedge z$ & $s\ge m/3$ for $n\ge3$~\cite[\S4.3.1, Prop.~24]{GRfull} & $1$ & $1$\\
9 & $\overline{x\wedge y\wedge z}$ & as row 8, for $n\ge1$~\cite[\S4.3.1]{GRfull} & $1$ & $1$\\
10 & $\operatorname{maj}(x,y,z)$ & $\Omega(m^{1-1/(\lfloor n/2\rfloor+1)})$~\cite[\S4.2, Lemmas~19, 20]{GRfull} & $7/8$ & $11/12$\\
11 & $\mathbf1[x=y=z]$ & $\Omega(m^{1-1/(\lfloor n/4\rfloor+1)})$~\cite[\S4.3.4, Lemmas~26, 27]{GRfull} & $3/4$ & $5/6$\\
12 & $\overline{\mathbf1[x=y=z]}$ & as row 11~\cite[\S4.3.4]{GRfull} & $3/4$ & $5/6$\\
13 & $(x\oplus y)\wedge z$ & $\Omega(m^{1-1/\lfloor n/2\rfloor})$~\cite[\S4.3.2, Props.~21, 25]{GRfull} & $6/7$ & $10/11$\\
14 & $\overline{(x\oplus y)\wedge z}$ & as row 13~\cite[\S4.3.2]{GRfull} & $6/7$ & $10/11$\\
15 & $(x\vee y)\wedge z$ & $s\ge m/32$ for $n\ge3$~\cite[\S4.3.3, Prop.~25]{GRfull} & $1$ & $1$\\
16 & $\overline{(x\vee y)\wedge z}$ & as row 15, for $n\ge2$~\cite[\S4.3.3]{GRfull} & $1$ & $1$\\
17 & $(x\wedge y\wedge z)\vee(\bar y\wedge\bar z)$ & $\Omega(m^{1-1/(\lfloor n/4\rfloor+1)})$~\cite[\S4.3.5, Lemmas~29, 30]{GRfull} & $3/4$ & $5/6$\\
18 & $\overline{(x\wedge y\wedge z)\vee(\bar y\wedge\bar z)}$ & as row 17~\cite[\S4.3.5]{GRfull} & $3/4$ & $5/6$\\
\addlinespace
\multicolumn{5}{@{}l}{\emph{Dimension arguments~\cite[\S4.4]{GRfull}}}\\
19 & $x\oplus y\oplus z$ & $s\ge m$~\cite[\S4.4.1, Prop.~32]{GRfull} & $1$ & $1$\\
20 & $\mathbf1[x+y+z\ne1]$ & $s\ge m$~\cite[\S4.4.2, Prop.~33]{GRfull} & $1$ & $1$\\
\addlinespace
\multicolumn{5}{@{}l}{\emph{This paper; previously $\Omega(\sqrt{mn})$~\cite[\S4.5]{GRfull}}}\\
21 & $(x\wedge y)\oplus z$ & $\Omega(m^{3/5})$ for $n\ge2$ (Theorem~\ref{thm:ax-lower}) & $3/5$ & $3/5$\\
22 & $\mathbf1[x+y+z=1]$ & $\Omega(m^{2\ell/(3\ell+2)})$ for $n\ge4\ell-1$ (Theorem~\ref{thm:exact}) & $4/7$ & $3/5$\\
\bottomrule
\end{tabularx}
\caption{Lower bounds for the $22$ classes of query functions, with a representative $f$ of each class; a bar denotes a complement. ``As row~$k$'' means the same bound, proved in the same place. The last two columns give the exponent $\alpha$ for which the bound is $\Omega(m^\alpha)$, at $n=15$ and at $n=23$. References to~\cite{GRfull} are to arXiv:1612.09388v1.}
\label{tab:otherclasses}
\end{table}

For fixed $n\ge8$, the published exponents in these
classes are at least $2/3$, more than both $4/7$ and $3/5$.
For example, the two-adaptive decision-tree types have
exponent at least $2/3$ for every $n\ge3$, and the majority
type has exponent $1-1/(\lfloor n/2\rfloor+1)$.
The casewise density estimates and the linear bounds are
recorded in~\cite{GRfull}. Further comparisons appear
below. Thus the
new decoder-specific results finish the unrestricted lower-bound
argument, which we make explicit next.

\paragraph*{Published decoder-class comparisons.}\label{app:classes-explanation}
For completeness, here is why the published bounds suffice; Table~\ref{tab:otherclasses} gives the exact statement behind each of them.  Among the seven decision-tree classes (rows 1--7), the two constant functions admit no scheme at all, and for the other five a scheme is also an adaptive two-probe scheme with the same string~\cite[\S4.1]{GRfull}.  Since $s_A(m,n,2)$ does not decrease as $n$ grows, Kesh's $\Omega(m^{2/3})$ for $n=3$~\cite[Thm.~19]{Kesh18} and Baig and Kesh's $\Omega(m^{3/4})$ for $n=5$~\cite{BK20} hold for every larger $n$, so these classes are never the bottleneck for $n\ge3$; the exponent $1-1/\lfloor n/4\rfloor$ of~\cite[Thm.~1.4(b)]{GR15} is $2/3$ at $n=15$ and $4/5$ at $n=23$.  The majority estimate (row 10) has exponent $1-1/(\lfloor n/2\rfloor+1)$.  The ten density classes (rows 8, 9 and 11--18) are treated individually in Section~4.3 of the full version~\cite{GRfull}; their estimates are either linear or of the form $\Omega(m^{1-1/k})$ with $k=\lfloor n/2\rfloor$ (rows 13 and 14) or $k=\lfloor n/4\rfloor+1$ (rows 11, 12, 17 and 18).  Finally, the parity and non-exactly-one functions (rows 19 and 20) have linear lower bounds by their vector-space arguments.  For $n\ge8$ these exponents are at least $3/4$ in rows 3--7, $4/5$ in row 10, $3/4$ in rows 13 and 14, and $2/3$ in rows 11, 12, 17 and 18, so all twenty classes need $\Omega(m^{2/3})$ bits once $n\ge8$.  The proofs in~\cite[\S\S4.2--4.4]{GRfull} are written for schemes whose three probes read three distinct cells or three separate arrays; reading three copies of the memory turns any scheme into such a scheme with at most $3s$ cells, which changes only the constants.

For rows 17--18, the repeated address in the last step of the proof of Lemma~30 in~\cite{GRfull} is $x$, since the cycles lie in the $B,C$ projection. Indeed, more than $s$ edges on the removed edge-disjoint cycles give two labels with the same $x$-address. If they lie on one cycle, condition~(P1) of Definition~28 holds. Otherwise condition~(P2) holds, so Lemma~29 applies in either case.

The significance of this division is that the established arguments already give stronger estimates for twenty classes.  Only the AND--XOR and EXACTLY-ONE cases required additional structural ideas.  Theorem~\ref{thm:ax-lower} and Theorem~\ref{thm:exact} provide the corresponding lower bounds, allowing us to remove the restriction that the decoder is fixed.

\section{Lower bounds for arbitrary three-input decoders}\label{sec:combine}
We now combine the established twenty-class estimates with the two exceptional-function results.  Recall that $s_N(m,n,3)$ permits a different Boolean function for each requested coordinate, whereas $s_N^f(m,n,3)$ requires a single fixed decoder $f$.

\begin{theorem}[Unrestricted three-probe lower bounds]\label{thm:uniform}
For every fixed integer $n\ge15$, every exact three-non-adaptive-bit-probe encoding of all $m$-bit strings of Hamming weight at most $n$ has storage
$s_N(m,n,3)=\Omega(m^{4/7}).$
For every fixed integer $n\ge23$, the stronger bound
$s_N(m,n,3)=\Omega(m^{3/5})$
holds.  More generally, for every integer $\ell\ge3$ and every fixed $n\ge4\ell-1$,
\[
s_N(m,n,3)=\Omega\bigl(m^{\min\{3/5,\,2\ell/(3\ell+2)\}}\bigr);
\]
in particular, $s_N(m,n,3)=\Omega(m^{6/11})$ for $n\ge11$ and $\Omega(m^{10/17})$ for $n\ge19$, and the two bounds above are the cases $\ell=4$ and $\ell=6$.  The constants implicit in $\Omega(\cdot)$ may depend on $n$ but are independent of $m$.
\end{theorem}
\begin{proof}
Consider an arbitrary scheme with storage length $s$, possibly using different Boolean decoding functions at different coordinates.  By the reduction in Section~\ref{sec:intro}, it contains a scheme with a single decoding function $f$ and the same $s$ bits for a universe of $M\ge m/256$ coordinates; for large $m$ we have $M\ge n$, so this scheme stores all sets of size at most $n$.

Let $f$ belong to one of the twenty nonexceptional classes.  The published estimates summarised in Section~\ref{sec:prior} show that the restricted scheme requires $\Omega(M^{2/3})$ bits when $n\ge8$.  This is more than every bound claimed, since each claim has $n\ge11$ and an exponent less than $2/3$.  Input equivalence changes storage by at most a factor of two, as explained in Section~\ref{sec:model}, and hence does not change these exponents.

Next, suppose that $f$ is input-equivalent to the AND--XOR decoder.  Theorem~\ref{thm:ax-lower} applies already for sets of size at most two and gives $s=\Omega(M^{3/5})$, which implies all the desired conclusions, since every claimed exponent is at most $3/5$.  Finally, if $f$ is input-equivalent to EXACTLY-ONE, Theorem~\ref{thm:exact} gives $s=\Omega_\ell(M^{2\ell/(3\ell+2)})$ whenever $n\ge4\ell-1$; with $\ell=4$ this is $\Omega(M^{4/7})$ for $n\ge15$, and with $\ell=6$ it is $\Omega(M^{3/5})$ for $n\ge23$.

Thus the appropriate bound holds in all $22$ equivalence classes.  Since $M\ge m/256$, replacing $M$ by $m$ changes only the implicit constant.  This establishes all the assertions.
\end{proof}

\begin{remark}[Different capacities and the limiting exponent]\label{rem:scope}
The bound $\Omega(m^{3/5})$ for the AND--XOR decoder uses only two nonzero input coordinates.  The EXACTLY-ONE bound has a different dependence on sparsity: its exponent $2\ell/(3\ell+2)$ approaches $2/3$ as the fixed capacity $4\ell-1$ increases.  This does not give an unrestricted $\Omega(m^{2/3-\varepsilon})$ lower bound for all decoding functions, because the current AND--XOR estimate remains at exponent $3/5$.  The bounds for $n\ge11$, $n\ge15$, $n\ge19$ and $n\ge23$ are the cases $\ell=3,4,5,6$ of the general form in Theorem~\ref{thm:uniform}.
\end{remark}

\begin{remark}[Towards quadratic tests]\label{rem:obstacle}
The cubic test $R_F$ of Section~\ref{sec:ax} agrees with $q_uq_v$ on every
assignment under which the chosen negative query $q_w$ vanishes. One may try
to add further multiples of queries $q_x$, for $x$ in a set $N$ of negative
queries, along longer paths or with several witnesses. If simultaneously distinguishing tests of degree two
could be found in this way for $\Omega(p^3/s^2)$ pairs, the dimension count in
the proof of Theorem~\ref{thm:ax-lower}, now with $D_2(3s)=O(s^2)$, would give
$m=O(s^{4/3})$, that is, $s=\Omega(m^{3/4})$. Such a test needs particular
witnesses. Let $u,v$ satisfy $a(u)\ne a(v)$ and $c(u)\ne c(v)$, and suppose that
no $x\in N$ has $(a(x),b(x))=(a(u),b(u))$ or $c(x)=c(v)$. Let $K$ be the set of
the eight assignments in which $A_{a(u)}$, $B_{b(u)}$ and $C_{c(v)}$ take arbitrary
values and all other cells are $0$. Every $q_x$ with $x\in N$ vanishes on $K$,
and on $K$ we have $q_uq_v=A_{a(u)}B_{b(u)}C_{c(v)}$, which is $1$ at exactly one
point. Each monomial of degree at most two is $1$ at an even number of points
of $K$, hence so is every polynomial of degree at most two, and none of them
agrees with $q_uq_v$ on $K$. Exchanging $u$ and $v$, a quadratic test for
$\{u,v\}$ therefore needs a negative query with the address pair of $u$ or the
cell $C_{c(v)}$, and one with the address pair of $v$ or the cell $C_{c(u)}$. By
Lemma~\ref{lem:ax-forest}, at most $2(s-1)$ elements share their address pair
with another element; for a pair of other elements, these negative queries
$x,x'$ must have $c(x)=c(v)$ and $c(x')=c(u)$. Such a query can remove the
monomial $A_{a(u)}B_{b(u)}C_{c(v)}$, for instance through the term
$A_{a(u)}B_{b(u)}q_x$, but this brings in the monomial
$A_{a(u)}B_{b(u)}A_{a(x)}B_{b(x)}$ of degree four before Boolean reduction, which may have lower degree if factors repeat; we have not found a way to complete this for enough pairs. Finally, the four-cycle-free case already gives a stronger bound.
If $G$ has no four-cycle, then two
cells of $A$ have at most one common neighbour, so
$\sum_b\binom{d(B_b)}{2}\le\binom s2$, where $d(B_b)$ is the degree of $B_b$ in
$G$. By convexity the left-hand side is at least $p(p-s)/(2s)$, so
$p<s+s^{3/2}$, and Lemma~\ref{lem:ax-forest} gives $m\le p+s-1<3s^{3/2}$, that
is, $s=\Omega(m^{2/3})$.
\end{remark}
\paragraph*{Declaration of AI-assisted writing tools.}
During the preparation of this manuscript, ChatGPT and Claude was
used to assist with language editing and checking the presentation
of mathematical arguments. The authors reviewed the mathematical
content and take responsibility for the manuscript.

\bibliography{references}

\end{document}